\documentclass[10pt,a4paper,twocolumn]{article}

\usepackage{soul}
\usepackage[normalem]{ulem}
\usepackage[T1]{fontenc}
\usepackage[utf8]{inputenc}
\usepackage{amsmath}
\usepackage{textcomp}
\usepackage{microtype}
\usepackage{bm}
\usepackage{siunitx}
\usepackage[version=4]{mhchem}
\usepackage{graphicx}
\usepackage[font=small,labelfont=bf]{caption}
\DeclareCaptionLabelSeparator{bar}{\,\textbar\,}
\usepackage{array}
\usepackage{tabularx}
\usepackage{multirow}
\usepackage{subcaption}
\newcolumntype{P}[1]{>{\centering\arraybackslash}p{#1}}
\newcolumntype{M}[1]{>{\centering\arraybackslash}m{#1}}

\renewcommand{\figurename}{Fig.}
\usepackage{xcolor}

\usepackage[a4paper,top=2.5cm,bottom=2.5cm,left=2.0cm,right=2.0cm,columnsep=0.8cm]{geometry}
\usepackage{titlesec}
\usepackage[style=nature,backend=biber,defernumbers=true,doi=false,url=false,eprint=false,isbn=false]{biblatex}
\DeclareBibliographyCategory{maintext}
\newrobustcmd{\markmaincite}{\ifnumequal{\value{refsegment}}{0}{\addtocategory{maintext}{\thefield{entrykey}}}{}}
\AtEveryCitekey{\markmaincite}
\DeclareSourcemap{
  \maps[datatype=bibtex]{
    \map{
      \pertype{misc}
      \step[fieldsource=eprint, final]
      \step[fieldset=howpublished, origfieldval]
      \step[fieldsource=howpublished, match=\regexp{\A(.+)\Z}, replace=\regexp{Preprint\x20at\x20\\url\{https://arxiv.org/abs/$1\}}]
    }
  }
}
\RenewCommandCopy{\cite}{\supercite}
\usepackage[colorlinks=true,citecolor=blue,linkcolor=blue,urlcolor=blue]{hyperref}
\usepackage{letltxmacro}
\makeatletter
\LetLtxMacro\orighyperref\hyperref
\DeclareRobustCommand*{\hyperref}{\@ifnextchar[{\blackhyperref}{\orighyperref}}
\def\blackhyperref[#1]#2{{\hypersetup{linkcolor=black}\orighyperref[#1]{#2}}}
\makeatother

\titleformat{\section}{\bfseries\normalsize}{}{0pt}{}
\titlespacing*{\section}{0pt}{12pt plus 2pt minus 2pt}{6pt}
\titleformat{\subsection}{\bfseries\itshape\normalsize}{}{0pt}{}
\titlespacing*{\subsection}{0pt}{9pt plus 2pt minus 2pt}{4pt}
\titleformat{\subsubsection}{\itshape\normalsize}{}{0pt}{}
\titlespacing*{\subsubsection}{0pt}{6pt plus 2pt minus 2pt}{3pt}

\newbibmacro{string+doi}[1]{\iffieldundef{doi}{#1}{\href{https://doi.org/\thefield{doi}}{#1}}}
\DeclareFieldFormat{journaltitle}{\usebibmacro{string+doi}{\mkbibemph{#1}}}
\DeclareFieldFormat[article]{volume}{\usebibmacro{string+doi}{\mkbibbold{#1}}}
\DeclareFieldFormat[article]{pages}{\usebibmacro{string+doi}{#1}}
\DeclareCiteCommand{\citenum}{}{\printtext[bibhyperref]{\printfield{labelnumber}}}{\multicitedelim}{}
\DeclareBibliographyDriver{misc}{%
  \usebibmacro{bibindex}%
  \usebibmacro{begentry}%
  \usebibmacro{author}%
  \setunit{\addperiod\space}%
  \printfield[noformat]{title}%
  \setunit{\addperiod\space}%
  \printfield{howpublished}%
  \setunit{\addspace}%
  \printtext[parens]{\thefield{year}}%
  \usebibmacro{finentry}}

\makeatletter
\newcommand{\@affil}{}
\newcommand{\affil}[1]{\gdef\@affil{#1}}
\renewcommand{\@maketitle}{%
  \begin{center}
    {\fontsize{17}{21}\selectfont\@title\par}
    \vskip 14pt
    {\normalsize\@author\par}
    \vskip 8pt
    {\footnotesize\itshape\@affil\par}
  \end{center}
  \vskip 14pt}
\renewenvironment{abstract}{%
  \list{}{\leftmargin 1.2cm \rightmargin 1.2cm}\item\relax
  \bfseries\small}
  {\endlist\vskip 20pt}
\makeatother

\newcommand{\supplink}[1]{\hyperlink{cite.0@SupplInfo}{\textcolor{blue}{#1}}}

\begin{document}

\title{Bulk superconducting gap and pair-breaking excitation in bilayer nickelates}
\author{Abhi Suthar$^{1}$, Matías Bejas$^{2}$, Vignesh Sundaramurthy$^{1}$, Jiaxin Yan$^{3}$, Feiyu Li$^{3,4}$, Congcong~Le$^{5}$, Andreas~P.~Schnyder$^{1}$, Xianxin Wu$^{6}$, Pascal Reiss$^{1}$, Junjie Zhang$^{3,*}$, Bernhard Keimer$^{1,*}$, Andrés Greco$^{2,*}$, Matthias Hepting$^{1,*}$}
\affil{$^{1}$Max Planck Institute for Solid State Research, Heisenbergstra{\ss}e 1, 70569 Stuttgart, Germany\\
$^{2}$Facultad de Ciencias Exactas, Ingeniería y Agrimensura and Instituto de Física Rosario (UNR-CONICET), Avenida Pellegrini 250, 2000 Rosario, Argentina\\
$^{3}$State Key Laboratory of Crystal Materials, Institute of Crystal Materials, Shandong University, Jinan, China\\
$^{4}$College of Materials Science and Engineering, Qingdao University of Science \& Technology, Qingdao 266042, China\\
$^{5}$Hefei National Laboratory, Hefei 230088, China\\
$^{6}$Institute of Theoretical Physics, Chinese Academy of Sciences, Beijing 100190, China\\
$^{*}$Corresponding authors: junjie@sdu.edu.cn, b.keimer@fkf.mpg.de, agreco@fceia.unr.edu.ar, hepting@fkf.mpg.de}

\twocolumn[
\begin{@twocolumnfalse}
\maketitle
\begin{abstract}
The energy scale and structure of the superconducting gap hold the key to the pairing mechanism of unconventional superconductors.
However, in the bilayer nickelates\cite{Sun2023,Ko2025,Puphal2026NRP}, studies have not yet converged on the size and symmetry of the gap, or on the temperature at which pairing sets in across most of the sample\cite{LiBulk,Mandyam2026}.
Here we use polarized electronic Raman scattering to resolve the breaking of Cooper pairs in pressurized La$_2$SmNi$_2$O$_7$ single crystals.
Whereas zero resistance and diamagnetic shielding depend on how superconducting regions are distributed and connected, the Raman pair-breaking response sums the contributions of all superconducting regions within the probed volume, irrespective of their connectivity.
We find that the pair-breaking peak lies at $23$-$25\,\mathrm{meV}$, about twice the gap, and emerges only near the onset of diamagnetic shielding, some $30\,\mathrm{K}$ below the resistive onset.
Our observed gap therefore belongs to the sample volume that becomes superconducting at the diamagnetic onset and not at the resistive one.
The ratio of this gap to the diamagnetic onset temperature yields a modest pairing strength.
Comparing the symmetry-resolved spectra with multiorbital calculations for an $s_{\pm}$ state, we further show that the gap resides predominantly on a single Fermi-surface sheet.
This distribution requires the Cooper-pair wavefunction to change sign in real space, between pairing on the same Ni site and pairing across the bilayer.
Our results provide a benchmark for microscopic theories and indicate which spectroscopic markers are meaningful in heterogeneous superconductors.
\end{abstract}
\end{@twocolumnfalse}
]

Superconductivity in the bilayer nickelates was discovered in La$_3$Ni$_2$O$_7$ single crystals under pressure, with a resistive onset near $80\,\mathrm{K}$\cite{Sun2023}, and onsets near $100\,\mathrm{K}$ have since been reported\cite{LiBulk}.
In strained films, superconductivity was achieved at ambient pressure, initially at about $40\,\mathrm{K}$\cite{Ko2025} and more recently at about $60\,\mathrm{K}$\cite{Zhou2026NSR,WangZ2026growth}.
This rapid increase is reminiscent of the early progress in cuprate research, where the record transition temperature was raised within several years from about $30\,\mathrm{K}$ in La$_{2-x}$Ba$_x$CuO$_4$ to above $110\,\mathrm{K}$ in Bi-based and above $130\,\mathrm{K}$ in Hg-based multilayer compounds.
Whereas phase-pure cuprate samples with sharp transitions were obtained soon after the initial mixed-phase polycrystalline samples, the synthesis of bilayer nickelates continues to require considerable technical finesse\cite{WangN2024,LiBulk,Puphal2026NRP}, and still their superconducting properties vary strongly between samples.

\begin{figure*}[t]
\centering
\includegraphics[width=1\linewidth]{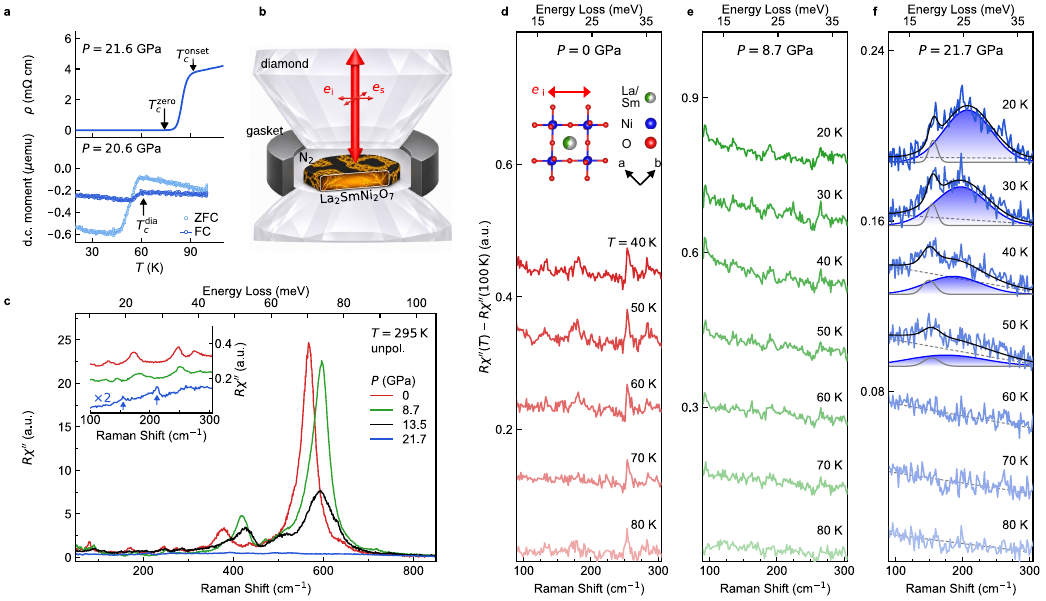}
\caption{\textbf{Superconducting transitions and Raman response of La$_2$SmNi$_2$O$_7$ under pressure.}
\textbf{a}, Resistivity and zero-field-cooled and field-cooled d.c.\ magnetic moment of pressurized La$_2$SmNi$_2$O$_7$ single crystals, adapted from Ref.~\citenum{LiBulk}. Arrows mark the resistive onset $T_c^{\mathrm{onset}}$, the zero-resistance temperature $T_c^{\mathrm{zero}}$ and the onset of diamagnetic shielding $T_c^{\mathrm{dia}}$.
\textbf{b}, Schematic of the Raman experiment in the diamond anvil cell, with nitrogen as pressure-transmitting medium. The red arrow indicates the incident and backscattered laser light, and $\mathbf{e}_\mathrm{i}$ and $\mathbf{e}_\mathrm{s}$ the polarizations of the incident and scattered light. Yellow lines sketch one possible distribution of superconducting filaments between $T_c^{\mathrm{dia}}$ and $T_c^{\mathrm{onset}}$.
\textbf{c}, Raman response at room temperature, measured for pressures across the monoclinic-to-tetragonal structural phase transition. The inset enlarges the range between $100$ and $300\,\mathrm{cm}^{-1}$, with the spectra offset vertically for clarity. The $21.7\,\mathrm{GPa}$ spectrum is multiplied by 2. Arrows mark features near $150\,\mathrm{cm}^{-1}$ and $218\,\mathrm{cm}^{-1}$, discussed below.
\textbf{d}-\textbf{f}, Difference spectra $R\chi''(T)-R\chi''(100\,\mathrm{K})$ at the indicated pressures, offset vertically. The inset in \textbf{d} gives a top-view of the NiO$_2$ plane of La$_2$SmNi$_2$O$_7$ with the $a$ and $b$ axes of the monoclinic unit cell indicated. In \textbf{f}, black lines are fits (see Methods) composed of the pair-breaking peak (shaded), the feature near $150\,\mathrm{cm}^{-1}$ (grey) and a linear background (dashed). The pair-breaking peak emerges below $60\,\mathrm{K}$.
All spectra are unpolarized, with the incident light $\mathbf{e}_\mathrm{i}$  polarized along the Ni-O bond direction and no analyser for the scattered light.}
\label{fig:1}
\end{figure*}

Both in crystals and in films, zero resistance is often reached only tens of kelvin below the resistive onset or not at all\cite{Hou2023,ZhangY2024,ZhouY2025,LiBulk,Guo2025,Cao2025,Ko2025,Zhou2026NSR,WangZ2026growth,Shen2026,SunARPES2026,Li2026,Miao2026,Fan2026,WangSTM2026,Liang2026STM}.
In pressurized crystals, local magnetometry has revealed a superconducting state that is heterogeneous on the micrometre scale\cite{Mandyam2026}, and diamagnetic volume fractions range from below $1\%$ to more than $80\%$\cite{LiBulk,ZhouY2025,WangN2024,Mandyam2026}.
Notably, the transitions remain separated even in phase-pure La$_2$SmNi$_2$O$_7$ crystals, with the resistive onset at $T_c^{\mathrm{onset}}=92\,\mathrm{K}$, zero resistance at $T_c^{\mathrm{zero}}=73\,\mathrm{K}$ and diamagnetic shielding below $T_c^{\mathrm{dia}}=60\,\mathrm{K}$ (Fig.~\ref{fig:1}a)\cite{LiBulk}.
For establishing where in this sequence Cooper pairs form in most of the sample volume, neither zero resistance nor diamagnetic shielding provides a direct measure, since both detect supercurrents carried by the pairs rather than the pairs themselves.
Although supercurrents appear as soon as pairs form in a homogeneous sample with negligible phase fluctuations, the two separate when only part of the sample superconducts, when pairing precedes global phase coherence, or both.
Such a separation has been discussed for granular and disordered materials\cite{Beloborodov2007,Sacepe2020} and for unconventional superconductors\cite{Emery1995,Pan2001}, but which of these mechanisms is relevant in the bilayer nickelates has remained open.

The separation of these signatures also obscures the determination of the pairing strength, commonly expressed for unconventional superconductors by the ratio $2\Delta/k_{\mathrm{B}}T_c$ with $\Delta$ the superconducting gap\cite{Inosov2011}, since this ratio is meaningful only if the gap and the transition temperature refer to the same superconducting volume.
In bilayer nickelates, gap magnitudes ranging from a few meV to about $40\,\mathrm{meV}$ have been reported by point-contact Andreev spectroscopy (PCAS) on pressurized crystals\cite{Guo2025,Cao2025} and by angle-resolved photoemission spectroscopy (ARPES) and scanning tunnelling microscopy (STM) on strained films\cite{Shen2026,SunARPES2026,Li2026,Miao2026,Fan2026,WangSTM2026,Liang2026STM}.
Whether this condition is met remains unclear, since PCAS probes the vicinity of individual contacts and ARPES and STM are surface-sensitive.
The symmetry of the superconducting order parameter is likewise unsettled.
Whereas PCAS spectra have been interpreted in terms of both two-gap $s$-wave and nodal $d$-wave superconductivity\cite{Guo2025,Cao2025,ZhangZ2026}, most ARPES and STM studies of films indicate a nodeless gap\cite{Shen2026,Li2026,Miao2026,Fan2026,WangSTM2026,Liang2026STM}, which several of them associate with $s_{\pm}$ pairing\cite{Shen2026,Miao2026,Fan2026}.

Here we use polarized electronic Raman scattering to access the superconducting excitation spectrum of La$_2$SmNi$_2$O$_7$ single crystals under pressure (Fig.~\ref{fig:1}b).
The signal is collected from a spot of several micrometres and a depth of tens of nanometres (Methods, section `\hyperref[meth:raman]{Raman measurements}'), which makes Raman scattering a bulk-sensitive probe of the gap.
Unlike transport, PCAS and magnetization, Raman scattering detects the breaking of Cooper pairs directly, as a peak near twice the gap energy, and its polarization dependence constrains where on the Fermi surface the gap opens, as demonstrated for the gap nodes in the cuprates\cite{Devereaux2007}. The pair-breaking response arises from superconducting regions whether or not they are connected or phase coherent, with an intensity that increases with the superconducting volume fraction.
We observe a pair-breaking peak at $23$-$25\,\mathrm{meV}$ that emerges only close to the diamagnetic transition, well below the resistive signatures.
Pairing in most of the sample therefore sets in only at this transition, which suggests a small superconducting volume fraction as the origin of the resistive signatures.
Relative to the diamagnetic transition temperature, the peak energy corresponds to a modest pairing strength, and the comparison of the measured polarization dependence with multiorbital Raman calculations for an $s_{\pm}$ state\cite{Bejas2026,Zhan2026} places the gap predominantly on a single Fermi-surface sheet.

We focus on the Sm-substituted compound, which combines a higher $T_c$ than La$_3$Ni$_2$O$_7$ with enhanced phase purity\cite{LiBulk}, and first characterize its structure and normal-state Raman spectrum under pressure.
At room temperature, the pronounced Raman-active phonons of the monoclinic $P2_1/m$ structure\cite{LiBulk} lose intensity with increasing pressure and have vanished at $21.7\,\mathrm{GPa}$, where the structure is tetragonal $I4/mmm$\cite{LiBulk,Huang2026} (Fig.~\ref{fig:1}c).
The spectrum at this pressure consists of an almost featureless background with a weak feature near $150\,\mathrm{cm}^{-1}$ and a phonon near $218\,\mathrm{cm}^{-1}$ (Fig.~\ref{fig:1}c, inset, and Methods, section `\hyperref[ed:assignment]{Assignment of spectral features}').

To isolate the changes of spectral weight on cooling, we subtract at each pressure the spectrum recorded at $100\,\mathrm{K}$, a temperature above all reported superconducting transitions (Methods, section `\hyperref[ed:fits]{Analysis of spectra}').
At $0$ and $8.7\,\mathrm{GPa}$, in the monoclinic phase, the difference spectra show only weak changes (Fig.~\ref{fig:1}d,e).
In stark contrast, the difference spectra at $21.7\,\mathrm{GPa}$ are dominated by a broad peak (Fig.~\ref{fig:1}f).
It appears below about $60\,\mathrm{K}$, gains intensity on cooling and shifts to higher energy, with its maximum near $200\,\mathrm{cm}^{-1}$ ($25\,\mathrm{meV}$) at $20\,\mathrm{K}$.
The peak appears at a similar energy on different spots and crystals and with a second excitation wavelength (Methods, section `\hyperref[ed:reproducibility]{Consistency across sample spots, crystals and excitation wavelengths}').
Its absence at lower pressures, its shift to higher energy on cooling and its onset close to $T_c^{\mathrm{dia}}$, well below $T_c^{\mathrm{zero}}$ and $T_c^{\mathrm{onset}}$, identify it as the pair-breaking peak of the bulk superconducting phase.

The fits in Fig.~\ref{fig:1}f contain a second, narrower component near $150\,\mathrm{cm}^{-1}$, which exhibits a strong temperature dependence below 60 K.
Nonetheless, a corresponding feature is already present at room temperature (Fig.~\ref{fig:1}c, inset) and is therefore not a collective mode of the superconducting state.
We tentatively attribute the feature to a phonon, although a definite assignment remains open (Methods, section `\hyperref[ed:assignment]{Assignment of spectral features}').

To identify the electronic states that carry the superconducting gap, we resolve the pair-breaking excitation by symmetry and compare it with multiorbital Raman calculations.
In multiorbital superconductors, the gap has to be described both in the orbital basis, in which the pairing interaction acts, and in the band basis, in which the gap opens on the Fermi-surface sheets.
Since in electronic Raman scattering the coupling of light to the electronic states on each sheet is weighted by the same orbital composition that enters the gap on that sheet\cite{Devereaux2007,Bejas2026,Zhan2026}, the symmetry dependence of the pair-breaking peak constrains how the orbital pairing is distributed over the Fermi-surface sheets.

\begin{figure*}[!tp]
\centering
\includegraphics[width=0.95\linewidth]{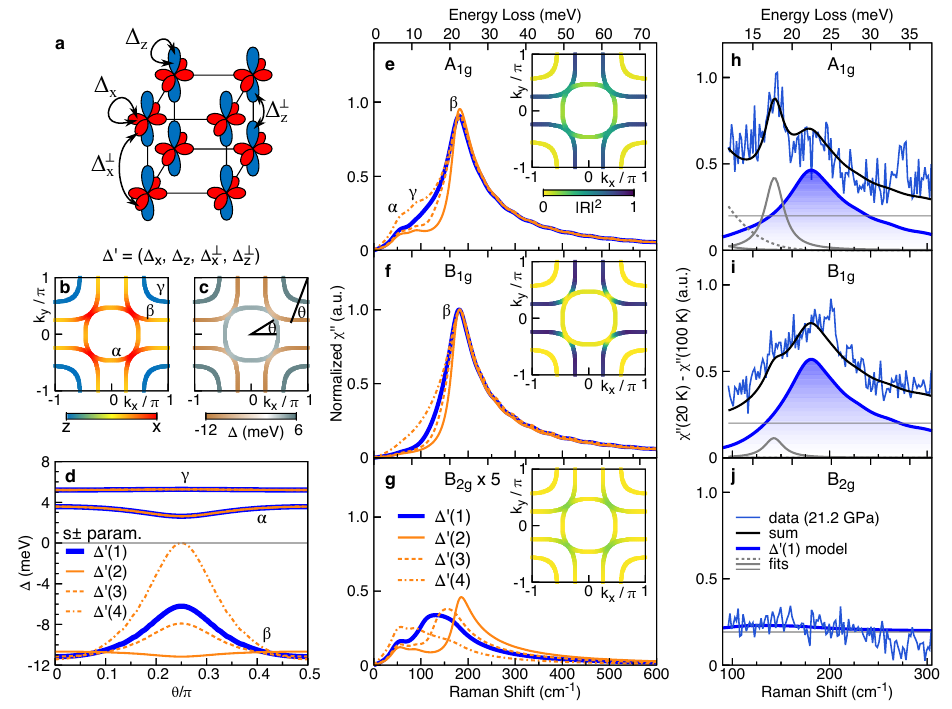}
\caption{\textbf{Multiorbital gap structure, calculated pair-breaking response, and comparison with polarization-resolved spectra.}
\textbf{a}, Schematic of the two NiO$_2$ layers of a bilayer, with a $3d_{x^2-y^2}$ ($x$, red) and a  $3d_{z^2}$ ($z$, blue) orbital on each Ni site. Arrows indicate the pairing of electrons on the same Ni site ($\Delta_{x}$, $\Delta_{z}$) and on the two vertically stacked Ni sites ($\Delta_{x}^{\perp}$, $\Delta_{z}^{\perp}$). The four pairing amplitudes are collected in $\Delta'$, which defines the $s_{\pm}$ state. Our main scenario is $\Delta'(1)$, which best reproduces the measured lineshape (\textbf{f}, \textbf{h}-\textbf{j}), with the corresponding parameters given in Methods, section `\hyperref[meth:gaps]{Gap structure of the $s_\pm$ state}'.
\textbf{b}, Calculated Fermi surface with the sheets $\alpha$, $\beta$ and $\gamma$, coloured by their orbital character from $z$ (blue) to $x$ (red).
\textbf{c}, Gap distribution of the $s_{\pm}$ state on the Fermi surface for the main scenario $\Delta'(1)$, with the colour scale indicating its sign and magnitude.
\textbf{d}, Gap of the $s_{\pm}$ state for our main scenario $\Delta'(1)$ (blue) on the three sheets as a function of the angle $\theta$ indicated in \textbf{c}. The three alternative $s_{\pm}$ states $\Delta'(2)$, $\Delta'(3)$ and $\Delta'(4)$ (orange, line styles as in the legend) have nearly the same gaps on the $\alpha$ and $\gamma$ sheets and differ in the anisotropy of the gap on the $\beta$ sheet.
\textbf{e}-\textbf{g}, Calculated Raman response in the $A_{1g}$ (\textbf{e}), $B_{1g}$ (\textbf{f}) and $B_{2g}$ (\textbf{g}) channels for the four states in \textbf{d}, with a broadening $\Gamma=16\,\mathrm{cm}^{-1}$ and the $B_{2g}$ response multiplied by 5. Labels mark the sheets from which the features arise. Insets, squared Raman vertex $|R|^2$ on the Fermi-surface sheets, on a scale common to the three channels. The vertex enters the calculated response in \textbf{e}-\textbf{g} as a polarization-dependent factor (see Methods).
\textbf{h}-\textbf{j}, Difference spectra $R\chi''(20\,\mathrm{K})-R\chi''(100\,\mathrm{K})$ at $21.2\,\mathrm{GPa}$ in the $A_{1g}$ (\textbf{h}), $B_{1g}$ (\textbf{i}) and $B_{2g}$ (\textbf{j}) symmetry channels (blue; see Methods). The shaded blue profile is the calculated response for $\Delta'(1)$, which is the same curve as in \textbf{e}-\textbf{g}. The black line is the sum of this profile and other spectral components (see Methods), including the feature near $150\,\mathrm{cm}^{-1}$ and a background (grey).}
\label{fig:2}
\end{figure*}

We describe the low-energy states with a bilayer two-orbital model that contains the Ni $3d_{x^2-y^2}$ and $3d_{z^2}$ orbitals in both NiO$_2$ layers of a bilayer (Fig.~\ref{fig:2}a), with hopping parameters for the high-pressure phase\cite{Jiang2025PRL}.
Coupling across the bilayer through the shared apical oxygen yields the bonding $\alpha$ and $\gamma$ sheets and the antibonding $\beta$ sheet\cite{Luo2023}, with an orbital character that varies along $\alpha$ and $\beta$ and is almost pure $3d_{z^2}$ on $\gamma$ (Fig.~\ref{fig:2}b).

Strong antiferromagnetic coupling of the $3d_{z^2}$ orbitals across the bilayer favours interlayer pairing and an $s_{\pm}$ state with opposite gap signs on the bonding and antibonding sheets\cite{Yang2023,Sakakibara2024,Lu2024,Zhan2025,Gu2025,Khaliullin2026}, consistent with the nodeless gap inferred from ARPES and STM on films\cite{Shen2026,Li2026,Miao2026,WangSTM2026,Liang2026STM}.
Other pairing states\cite{Jiang2024,Fan2024,Zhan2026npj} are compared in Methods, section `\hyperref[ed:pairing]{Calculated Raman response of alternative pairing states}'.
In the $s_{\pm}$ state, whose pairing amplitudes are collected in $\Delta'$ (Fig.~\ref{fig:2}a), the interlayer $3d_{z^2}$ amplitude dominates and has the sign opposite to the on-site $3d_{z^2}$ amplitude\cite{Scholten2026}.
As a result, the on-site and interlayer contributions add on the antibonding $\beta$ sheet and partly cancel on the bonding $\alpha$ and $\gamma$ sheets (Methods, section `\hyperref[meth:gaps]{Gap structure of the $s_\pm$ state}').
In our main scenario, $\Delta'(1)$, the $\beta$ gap ranges from about $6\,\mathrm{meV}$ on the zone diagonal to $11\,\mathrm{meV}$ near the zone boundary, a moderate anisotropy similar to that reported by ARPES on films\cite{Shen2026}, and the $\alpha$ and $\gamma$ gaps are about $3$ to $5\,\mathrm{meV}$, with the sign opposite to that of the $\beta$ gap (Fig.~\ref{fig:2}c,d and Methods, section `\hyperref[meth:gaps]{Gap structure of the $s_\pm$ state}').

The Raman vertices\cite{Devereaux2007,Bejas2026,Zhan2026} (Fig.~\ref{fig:2}e-g, insets, and Methods, section `\hyperref[meth:calc]{Raman response calculations}') are largest in magnitude on the $\beta$ sheet, in $B_{1g}$ near the zone boundary, where the $\beta$ gap is also largest.
In $A_{1g}$, the vertex is sizeable on the $\alpha$ sheet as well, and in $B_{2g}$ it is small on all sheets.
The calculated response weights these vertices with the gap on each sheet, so that the pair-breaking peak arises predominantly from the $\beta$ sheet, whereas the smaller $\alpha$ and $\gamma$ gaps contribute only weak features below about $100\,\mathrm{cm}^{-1}$ (Fig.~\ref{fig:2}e), the lower limit of our analysed spectra (Methods, section `\hyperref[ed:fits]{Analysis of spectra}').
The lineshape of the peak depends on the anisotropy of the $\beta$ gap.
The nearly isotropic $\beta$ gap of scenario $\Delta'(2)$ gives a steep low-energy edge.
In $\Delta'(4)$, the $\beta$ gap has an \textit{accidental} node on the zone diagonal\cite{WangZ2026}, which adds spectral weight on the low-energy side of the peak (Fig.~\ref{fig:2}d-f).
The intermediate anisotropy of $\Delta'(1)$, however, gives the closest match to the measured lineshape (Fig.~\ref{fig:2}f,h-j).

Comparing the measured polarization dependence with the calculation (Fig.~\ref{fig:2}h-j and Methods, section `\hyperref[ed:selection]{Applicability of polarization selection rules}'), we find that the peak is strongest in the $B_{1g}$ channel, about $20$-$25\%$ weaker in $A_{1g}$ and essentially absent in $B_{2g}$.
The calculated response of the main scenario, $\Delta'(1)$, reproduces this pattern, including the ratio of the $B_{1g}$ and $A_{1g}$ intensities, and peaks close to twice the maximum $\beta$ gap.
The comparable $A_{1g}$ and $B_{1g}$ intensities indicate weak Coulomb screening of the $A_{1g}$ response, as expected for this Fermi surface (Methods, section `\hyperref[ed:screening]{Absence of screening of the $A_{1g}$ response}').
In this description, the measured peak thus arises from the largest gap of the $s_{\pm}$ state, which opens on the $\beta$ sheet of mixed $3d_{x^2-y^2}$ and $3d_{z^2}$ character.

\begin{figure}[!tp]
\centering
\includegraphics[width=1\linewidth]{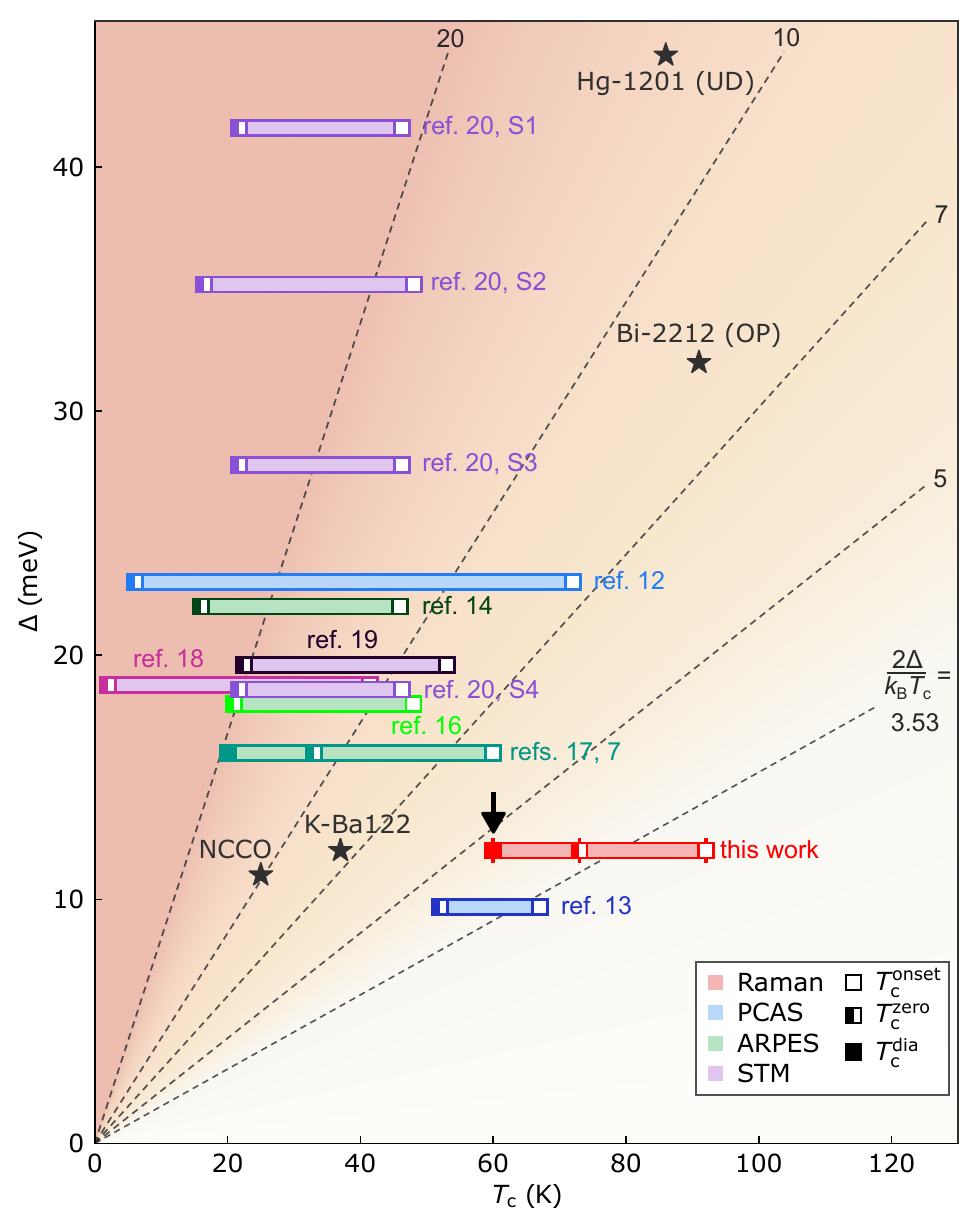}
\caption{\textbf{Pairing strength in bilayer nickelates and its dependence on the choice of transition temperature.}
Largest superconducting gap $\Delta$ reported in each study, plotted against the transition temperatures of the samples.
For a fixed $\Delta$, the horizontal bars illustrate how the inferred pairing strength $2\Delta/k_{\mathrm{B}}T_c$ would vary depending on whether $T_c$ is identified with the resistive onset $T_c^{\mathrm{onset}}$ (open symbol), zero resistance $T_c^{\mathrm{zero}}$ (half-filled symbol) or the onset of diamagnetism $T_c^{\mathrm{dia}}$ (filled symbol), where available.
Grey dashed lines mark constant ratios $2\Delta/k_{\mathrm{B}}T_c$, including the isotropic weak-coupling BCS value of $3.53$.
Colours of the bars distinguish the spectroscopic techniques.
Data on pressurized single crystals at $20$-$23\,\mathrm{GPa}$ were obtained by Raman scattering (this work, transition temperatures from Ref.~\citenum{LiBulk}) and point-contact Andreev spectroscopy (PCAS)\cite{Cao2025,Guo2025}.
Data on films at ambient pressure were obtained by angle-resolved photoemission spectroscopy (ARPES)\cite{Shen2026,Li2026,Miao2026} and scanning tunnelling microscopy (STM)\cite{Fan2026,WangSTM2026,Liang2026STM}.
For Ref.~\citenum{Miao2026}, $T_c^{\mathrm{dia}}$ is taken from the corresponding film growth study\cite{WangZ2026growth}.
For Ref.~\citenum{Liang2026STM}, bars at different $\Delta$ correspond to different regions and films (S1--S4).
Stars mark the largest gaps of reference superconductors, Nd$_{1.85}$Ce$_{0.15}$CuO$_4$ (NCCO)\cite{Xu2023}, Ba$_{0.6}$K$_{0.4}$Fe$_2$As$_2$ (K-Ba122)\cite{Inosov2011}, optimally doped (OP) Bi$_2$Sr$_2$CaCu$_2$O$_{8+\delta}$ (Bi-2212)\cite{Inosov2011}, and underdoped (UD) HgBa$_2$CuO$_{4+\delta}$ (Hg-1201)\cite{LeTacon2006}.
The arrow marks the pairing strength we assign to La$_2$SmNi$_2$O$_7$, with the gap and $T_c^{\mathrm{dia}}$ referring to the same superconducting volume.}
\label{fig:gap}
\end{figure}

\begin{figure}[!tp]
\centering
\includegraphics[width=0.99\linewidth]{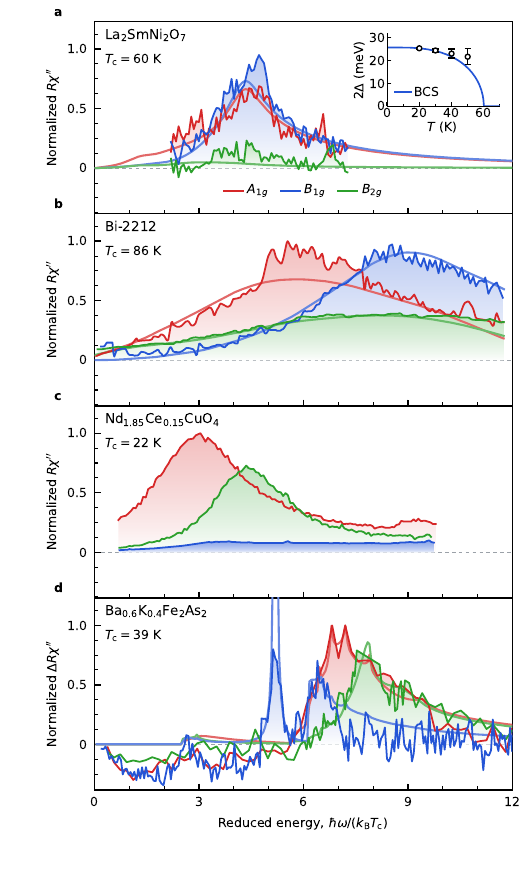}
\caption{\textbf{Pair-breaking excitation in nickelate, cuprate and iron-based superconductors.}
Electronic Raman response in the $A_{1g}$, $B_{1g}$ and $B_{2g}$ channels as a function of the reduced energy $\hbar\omega/k_{\mathrm{B}}T_c$, normalized in each panel to the maximum of the three channels, so that their relative intensities are preserved.
\textbf{a}, La$_2$SmNi$_2$O$_7$, with the fitted feature near $150\,\mathrm{cm}^{-1}$ and the background subtracted and $T_c=T_c^{\mathrm{dia}}$. Lightly colored solid lines show the calculated response of the $s_{\pm}$ state for $\Delta'(1)$ (Fig.~\ref{fig:2}). Inset, temperature dependence of $2\Delta$ from the fits of the unpolarized spectra in Fig.~\ref{fig:1}f, with a BCS curve as a guide to the eye.
\textbf{b}, Near-optimally hole-doped Bi$_2$Sr$_2$CaCu$_2$O$_{8+\delta}$, adapted from Ref.~\citenum{Einzel1996}, with solid lines showing the model calculation of the same reference.
\textbf{c}, Optimally electron-doped Nd$_{1.85}$Ce$_{0.15}$CuO$_4$, adapted from Ref.~\citenum{Blumberg2002}.
\textbf{d}, Optimally hole-doped Ba$_{0.6}$K$_{0.4}$Fe$_2$As$_2$, adapted from Ref.~\citenum{Boehm2014}, with solid lines showing the calculation of the same reference.}
\label{fig:3}
\end{figure}

\section*{Discussion}

The Raman pair-breaking response adds up the contributions of all superconducting regions within the probed volume and, unlike zero resistance and diamagnetic shielding, is largely independent of how these regions are distributed and connected.
Its emergence close to $T_c^{\mathrm{dia}}$ (Fig.~\ref{fig:1}a,f) therefore indicates that a substantial fraction of this volume, which extends far beyond a few unit cells, becomes superconducting only at this temperature.
The absence of a pair-breaking signal above $T_c^{\mathrm{dia}}$ within our sensitivity points to heterogeneity of the sample (Fig.~\ref{fig:1}b), rather than phase fluctuations of preformed Cooper pairs\cite{Emery1995}, as the origin of the separated signatures.
Local magnetometry has imaged such heterogeneity directly in La$_3$Ni$_2$O$_7$ under pressure\cite{Mandyam2026}, where it may arise from inhomogeneous shear stress under non-hydrostatic compression\cite{Mandyam2026,Puphal2026} or local variations in stoichiometry\cite{Mandyam2026}.
Our measurements are consistent with this picture and, unlike magnetic probes, also resolve the energy of the gap and constrain where on the Fermi surface it opens.

The gap and $T_c^{\mathrm{dia}}$ thus belong to the same superconducting volume, as required for a meaningful ratio $2\Delta/k_{\mathrm{B}}T_c$.
Referenced to $T_c^{\mathrm{dia}}$, the peak position, which we take as $2\Delta$, gives $2\Delta/k_{\mathrm{B}}T_c\approx4.4$-$4.8$ for the largest gap, whereas the resistive onset would yield $2.9$-$3.2$, below the isotropic weak-coupling value of $3.53$ (Fig.~\ref{fig:gap}).
The range reflects peak energies of $23$ and $25\,\mathrm{meV}$, measured on two crystals during different runs at slightly different pressures (Methods, section `\hyperref[meth:growth]{Sample growth and characterization}').
The ratios referenced to $T_c^{\mathrm{dia}}$ exceed this value, as is typical for the largest gap of an anisotropic multiband superconductor, and the peak energy is consistent with a BCS-like gap that closes near $T_c^{\mathrm{dia}}$ (Fig.~\ref{fig:3}a, inset).

Figure~\ref{fig:gap} compares this ratio with those inferred from other spectroscopies.
As in pressurized crystals\cite{LiBulk,Cao2025,Guo2025}, the resistive onset and zero resistance of films are typically separated by tens of kelvin\cite{Shen2026,Li2026,Miao2026,Fan2026,WangSTM2026,Liang2026STM}, with diamagnetism, where reported, setting in even lower\cite{Miao2026,WangZ2026growth}.
In contrast to our observation in crystals, where the gap closes near $T_c^{\mathrm{dia}}$, the gaps of films are reported to close near the resistive onset\cite{Shen2026,Li2026,Miao2026,Fan2026,WangSTM2026}.
If this onset were taken as the reference temperature, $2\Delta/k_{\mathrm{B}}T_c$ would range from about $6$ to $21$, varying substantially even between regions of the same film\cite{Liang2026STM}.
For comparison, the largest gaps of optimally doped iron arsenides and cuprates yield ratios of about $6$ to $8$ and $8$ to $10$, respectively\cite{Inosov2011}.
Ratios above $10$ have been discussed for underdoped cuprates\cite{LeTacon2006}, but values above $20$ have not been established for any other superconductor.

The film ratios thus span several coupling regimes, and some of them appear unusually high.
This spread may reflect the surface sensitivity of ARPES and STM in films only $1.5$ to a few unit cells thick, in which superconductivity can be partly granular\cite{Liang2026STM,Sacepe2020}.
A local gap is then not necessarily representative of the film as a whole, which precludes a reliable assignment of the bilayer nickelates to a specific coupling regime on the basis of these data.
PCAS on pressurized crystals faces a similar limitation, as one study suggests that its signal stems from small, filament-like superconducting channels\cite{Guo2025} and the other finds gaps of varying magnitude in different crystals\cite{Cao2025}, with ratios that differ between the two studies by about a factor of two.

The Raman response of La$_2$SmNi$_2$O$_7$ can also be compared directly with that of cuprate and iron-based superconductors (Fig.~\ref{fig:3}), in which the symmetry channels peak at distinct energies, because they sample regions or pockets with different gaps.
In the nickelate, the $A_{1g}$ and $B_{1g}$ peaks appear at the same energy and are both fairly symmetrical (Fig.~\ref{fig:3}a), suggesting that both are dominated by the largest gap on a single sheet.
In reduced units, this peak lies below those of Bi$_2$Sr$_2$CaCu$_2$O$_{8+\delta}$ and Ba$_{0.6}$K$_{0.4}$Fe$_2$As$_2$, whose maximum gaps correspond to $2\Delta/k_{\mathrm{B}}T_c\approx8$, and close to the peaks of Nd$_{1.85}$Ce$_{0.15}$CuO$_4$. In the latter, however, ARPES resolved a maximum gap on faint states inside an antiferromagnetic pseudogap\cite{Xu2023}, with $2\Delta/k_{\mathrm{B}}T_c\approx10$ (Fig.~\ref{fig:gap}), more than twice the reduced energies of the Raman peaks. In this material, short-range antiferromagnetic correlations reconstruct the electronic structure even without long-range order and may modify the relation between peak energy and gap, requiring a dedicated model of the Raman response. By contrast, neither density-wave order nor a pseudogap has been reported for the bulk high-pressure phase of La$_2$SmNi$_2$O$_7$, and our calculated pair-breaking response, which reproduces the measured peak, places it close to twice the maximum $\beta$ gap (Fig.~\ref{fig:2}).

In summary, the pair-breaking peak identifies $T_c^{\mathrm{dia}}$, about $30\,\mathrm{K}$ below the resistive onset, as the transition temperature of the bulk. Referenced to this temperature, the largest gap corresponds to a modest $2\Delta/k_{\mathrm{B}}T_c\approx4.4$-$4.8$. Among the pairing states considered, an $s_\pm$ state is most consistent with the measured lineshape and the indications of a nodeless gap in films (Methods, section `\hyperref[ed:pairing]{Calculated Raman response of alternative pairing states}'). In the multiorbital description of this state, the largest gap resides on the antibonding $\beta$ sheet of mixed $3d_{x^2-y^2}$ and $3d_{z^2}$ character, which is possible only if the dominant on-site and interlayer pairing amplitudes have opposite signs\cite{Zhan2025,Zhan2026npj,Gu2025}. The Cooper-pair wavefunction therefore changes sign in real space, between pairing on the same Ni site and pairing across the bilayer, whereas the relative sign of the gaps on different Fermi-surface sheets remains to be confirmed by phase-sensitive probes. The properties of the bulk gap determined here are of direct relevance to microscopic theories, since spin-fluctuation, dynamical mean-field and Eliashberg-type calculations typically assume a homogeneous system with the average crystal structure, which local or surface-sensitive measurements do not necessarily represent. Our results suggest that the resistive onset likewise reflects a small volume fraction, which the pair-breaking peak allows us to separate from the bulk, offering a strategy for determining the intrinsic pairing strength of other heterogeneous superconductors. What distinguishes this sample fraction, and whether pairing there precedes global phase coherence, are now the central open questions.

\emph{Note added:} Upon completion of this manuscript, we became aware of another high-pressure Raman study that reports a superconducting pair-breaking peak in the bilayer nickelate La$_3$Ni$_2$O$_7$\cite{ZhangH2026}. 

\printbibliography[category=maintext]

\section*{Methods}
\newrefsegment

\subsection*{Sample growth and characterization}\phantomsection
\label{meth:growth}

La$_2$SmNi$_2$O$_7$ single crystals were grown at ambient pressure from a K$_2$CO$_3$ flux under $0.2\,\mathrm{bar}$ of O$_2$, as described in Ref.~\citenum{LiBulk}.
They form elongated platelets with edge lengths up to about $220\,\mu\mathrm{m}$ and large $ab$-plane surfaces\cite{LiBulk}.
At ambient pressure the structure is monoclinic ($P2_1/m$, Extended Data Fig.~\ref{fig:raw}a), with Sm preferentially occupying the rare-earth site between the bilayers\cite{LiBulk}.
Under pressure, the structure transforms to tetragonal $I4/mmm$ (Extended Data Fig.~\ref{fig:raw}b) near $18\,\mathrm{GPa}$ at room temperature and remains tetragonal down to $20\,\mathrm{K}$ at about $20\,\mathrm{GPa}$\cite{LiBulk}, the conditions of our measurements.
Since diffraction shows no superstructure from an ordered arrangement of Sm and La on these sites, the average structure retains the $P2_1/m$ or $I4/mmm$ symmetry, respectively\cite{LiBulk,Huang2026}. However, local Sm/La disorder cannot be ruled out and would lower the symmetry (section `\hyperref[ed:assignment]{Assignment of spectral features}').

We measured four crystals from the same growth, labelled 1 to 4.
The room-temperature spectra in Fig.~\ref{fig:1}c were recorded on crystal~4 at ambient pressure, on crystal~2 at $8.7\,\mathrm{GPa}$, and on crystal~1 at $13.5$ and $21.7\,\mathrm{GPa}$.
The temperature-dependent difference spectra were recorded on crystal~4 at ambient pressure (Fig.~\ref{fig:1}d), on crystal~2 at $8.7\,\mathrm{GPa}$ (Fig.~\ref{fig:1}e) and on crystal~1 at $21.7\,\mathrm{GPa}$ (Fig.~\ref{fig:1}f).
The polarization-resolved spectra in Fig.~\ref{fig:2}h-j were recorded on crystal~2 at $21.2\,\mathrm{GPa}$ (Extended Data Fig.~\ref{fig:fourchannels}a,b), and an earlier run on the same crystal (run~1, $20.5\,\mathrm{GPa}$) is compared with them in Extended Data Fig.~\ref{fig:fourchannels}c.
The symmetry-resolved spectra in Fig.~\ref{fig:3}a are from crystal~2.
Crystal~3, measured at $21\,\mathrm{GPa}$, enters the comparison between crystals in \sbox0{\cite{SupplInfo}}Supplementary Figs.~\supplink{1} and \supplink{2}.

\subsection*{Raman measurements}\phantomsection
\label{meth:raman}

Raman spectra were recorded in backscattering geometry with a HORIBA Jobin Yvon LabRAM HR800 spectrometer. The \(632.8\,\mathrm{nm}\) line of a He-Ne laser was focused onto the \(ab\) plane of the crystal with a \(50\times\) microscope objective, giving a laser spot with a diameter of about $5\,\mu\mathrm{m}$ on the sample. From the in-plane optical conductivity of La$_3$Ni$_2$O$_7$\cite{Liu2024NatCommun}, we estimate a probing depth of $30$-$60\,\mathrm{nm}$ for the two excitation wavelengths. The laser power was approximately $2.4\,\mathrm{mW}$ before the objective and approximately $1\,\mathrm{mW}$ at the sample, after transmission through the objective, the cryostat window and the diamond anvil.
Elastically scattered light was suppressed with an ultralow-frequency filter consisting of two volume Bragg gratings. 
The photon polarizations are given in Porto's notation, $\bar z(e_ie_s)z$, with $x$ and $y$ parallel to the Ni-O-Ni bonds and $x'$ and $y'$ rotated by $45^\circ$, and the propagation directions $\bar z$ and $z$ are omitted in the main text. In the unpolarized $xu$ configuration, no analyser is inserted in the scattered light path, such that the spectra contain both $xx$ and $xy$ contributions.

The measured Stokes intensities were divided by the Bose factor $1+n_{\mathrm{B}}(\omega,T)$, with $n_{\mathrm{B}}(\omega,T)=[\exp(\hbar\omega/k_{\mathrm{B}}T)-1]^{-1}$, to obtain the Raman response $R\chi''(\omega,T)$, where $\chi''$ is the imaginary part of the Raman susceptibility and $R$ is an experimental constant\cite{Kretzschmar2013}.

High-pressure measurements were performed in a home-built Merrill-Bassett-type diamond anvil cell fitted with type IIa diamond anvils with \(400\,\mu\mathrm{m}\) culets. The rhenium gasket was pre-indented from \(250\,\mu\mathrm{m}\) to approximately \(50\,\mu\mathrm{m}\), and a \(200\,\mu\mathrm{m}\)-diameter hole was drilled to form the sample chamber. Nitrogen served as the pressure-transmitting medium. For low-temperature measurements, the cell was mounted in a cryostat. A cernox attached to the cell close to the gasket provided the nominal sample temperature.

\subsection*{Pressure determination}\phantomsection
\refstepcounter{section}\label{meth:pressure}

Pressure was determined at room temperature from the pressure-induced shift of the ruby $R_1$ fluorescence line, with both the $R_1$ and $R_2$ lines recorded (Supplementary Fig.~\supplink{3}a). Three to four ruby spheres were placed in the sample chamber as pressure markers, one near the sample, one near the gasket edge and the remaining ones between them, to assess spatial variations in pressure (inset of Supplementary Fig.~\supplink{3}a). The pressure quoted for each Raman measurement is the average over these markers. In all measurement runs, the pressures of the individual markers differed by at most about $1\,\mathrm{GPa}$, which limits the pressure inhomogeneity across the sample chamber to about $5\%$ at $20\,\mathrm{GPa}$.

Supplementary Fig.~\supplink{3}a shows representative ruby spectra recorded at room temperature on individual markers, whose pressures can therefore differ slightly from the averages quoted for the Raman measurements. Non-hydrostatic stress broadens the $R_1$ and $R_2$ lines and changes their separation. Between $8.5$ and $20.6\,\mathrm{GPa}$, both lines shift to longer wavelengths and remain well resolved, without a pronounced increase in linewidth or change in their separation. The conditions in the sample chamber therefore remain quasi-hydrostatic at room temperature at least up to about $20\,\mathrm{GPa}$, within the sensitivity of the ruby markers. Nevertheless, the ruby markers do not directly probe the local stress between the crystal and the diamond culet. Strain at this interface cannot therefore be excluded and is discussed as a possible origin of the feature near $150\,\mathrm{cm}^{-1}$ (section `\hyperref[ed:assignment]{Assignment of spectral features}').

\subsection*{Phonon calculations}\phantomsection
\refstepcounter{section}\label{meth:phonons}

To enable the identification of the phonons observed in the experiment, we performed ab initio phonon calculations at the $\Gamma$ point for the high-pressure structure. We employed the $I4/mmm$ unit cell of La$_3$Ni$_2$O$_7$ at $20\,\mathrm{GPa}$, similar to the pressure in the experiment. The phonon frequencies were calculated with density functional theory as implemented in Quantum ESPRESSO\cite{Giannozzi2009,Giannozzi2017}. The Perdew-Burke-Ernzerhof (PBE) exchange-correlation functional\cite{Perdew1996} and norm-conserving pseudopotentials were used. Lattice constants and internal atomic positions were relaxed at $20\,\mathrm{GPa}$ with a plane-wave cutoff of $80\,\mathrm{Ry}$, until the forces were below $0.01\,\mathrm{eV}/\text{\AA}$, starting from the $I4/mmm$ structure of La$_3$Ni$_2$O$_7$. The relaxed lattice constants are $a=3.72\,\text{\AA}$ and $c=19.58\,\text{\AA}$. The phonon frequencies at the $\Gamma$ point were obtained with density-functional perturbation theory (DFPT)\cite{Baroni2001} using a $16\times 16\times 16$ $\mathbf{k}$-point grid. The acoustic sum rule was imposed on the force constants at $\Gamma$, and the modes were classified by the irreducible representations of $D_{4h}$. The calculated frequencies are listed in Extended Data Table~\ref{A.5}.

\subsection*{Raman response calculations}\phantomsection
\refstepcounter{section}\label{meth:calc}

\subsubsection*{Model}
Using a bilayer two-orbital tight-binding model derived for La$_3$Ni$_2$O$_7$\cite{Luo2023,Gu2025}, we calculate the Raman response. The model contains the Ni $3d_{x^2-y^2}$ and $3d_{z^2}$ orbitals in each of the two NiO$_2$ layers of a bilayer, both of which contribute to the low-energy electronic structure under pressure\cite{Luo2023,ZhangY2023L,LaBollita2023}. The Hamiltonian is $H_{0} = \sum_{\bf k} \psi_{\bf k}^\dag H_{\bf k} \psi_{\bf k}$, with $\psi_{\bf k}^\dag = (x^{1\dag}_{\bf k}, z^{1\dag}_{\bf k},x^{2\dag}_{\bf k}, z^{2\dag}_{\bf k})$, where $x^{i\dag}_{\bf k}$ ($z^{i\dag}_{\bf k}$) creates an electron in the $3d_{x^2-y^2}$ ($3d_{z^2}$) orbital of layer $i=1,2$. The in-plane momentum is ${\bf k}=(k_x,k_y)$, with $k_x$ and $k_y$ along the Ni-O bonds and the lattice constant set to unity. The $4\times 4$ Hamiltonian matrix is
\begin{align}
  H_{\bf k} &=
  \begin{bmatrix}
  H^{11}({\bf k}) & H^{12}({\bf k}) \\
  H^{12}({\bf k})^\dagger & H^{22}({\bf k})
  \end{bmatrix},
  \label{eq:Hk}
\end{align}
where the $2\times 2$ blocks $H^{11}({\bf k})$ and $H^{22}({\bf k})$ contain the hopping within layers 1 and 2, and $H^{12}({\bf k})$ the hopping between them. Since the two layers are equivalent, $H^{11}({\bf k})=H^{22}({\bf k})$, with
\begin{align}
  H^{11}({\bf k}) &=
  \begin{bmatrix}
  T^{x}({\bf k}) & V({\bf k}) \\
  V({\bf k}) & T^{z}({\bf k})
  \end{bmatrix}.
  \label{eq:hop}
\end{align}
The diagonal elements
\begin{align}
T^{x/z}({\bf k})={}&2 t_{1}^{x/z} (\cos k_x+\cos k_y) \nonumber\\
&+ 4 t_{2}^{x/z} \cos k_x \cos k_y+ \epsilon^{x/z}-\mu
\end{align}
contain the nearest- and next-nearest-neighbour in-plane hoppings $t_{1}^{x/z}$ and $t_{2}^{x/z}$, the on-site energies $\epsilon^{x/z}$, and the chemical potential $\mu$. The off-diagonal element
\begin{align}
V({\bf k})=2 t_{3}^{xz} (\cos k_x-\cos k_y)
\label{eq:V}
\end{align}
describes the in-plane hybridization of the two orbitals through the nearest-neighbour hopping $t_{3}^{xz}$ between $3d_{x^2-y^2}$ and $3d_{z^2}$ orbitals. It vanishes along the zone diagonals $k_x=\pm k_y$, because this hopping has opposite signs along $x$ and $y$. The block coupling of the two layers is
\begin{align}
  H^{12}({\bf k}) &=
  \begin{bmatrix}
  t^{x}_{\perp} & V'({\bf k}) \\
  V'({\bf k}) & t^{z}_{\perp}
  \end{bmatrix},
  \label{eq:hop12}
\end{align}
where $t^{x}_{\perp}$ and $t^{z}_{\perp}$ are the hoppings between orbitals of the same type on the two vertically stacked Ni sites of the bilayer, and
\begin{align}
V'({\bf k})=2 t_{4}^{xz} (\cos k_x-\cos k_y)
\label{eq:Vp}
\end{align}
describes the hopping $t_{4}^{xz}$ between a $3d_{x^2-y^2}$ orbital in one layer and a $3d_{z^2}$ orbital on a neighbouring site of the other layer.

The hopping processes included in the model are sketched in Extended Data Fig.~\ref{fig:hoppings}a. 
We consider the hopping parameters and on-site energies in Extended Data Table~\ref{tab:hoppings}, which are taken from Ref.~\citenum{Jiang2025PRL} (Table~II, $19.7\,\mathrm{GPa}$) and were derived for La$_3$Ni$_2$O$_7$ in the tetragonal $I4/mmm$ structure, the structure of La$_2$SmNi$_2$O$_7$ at the pressure of our experiment\cite{LiBulk,Huang2026}. The chemical potential $\mu=-0.3\,\mathrm{meV}$ is fixed by the filling of $1.5$ electrons per Ni site, which corresponds to the nominal Ni $3d^{7.5}$ configuration with $1.5$ electrons in the $e_g$ orbitals. We also carried out a calculation using the parameters derived for La$_3$Ni$_2$O$_7$ in the orthorhombic $Fmmm$ structure at $29.5\,\mathrm{GPa}$ from Ref.~\citenum{Luo2023}, and the obtained Raman response was closely similar to that obtained for $I4/mmm$.

The Hamiltonian in the band basis, $H_{\bf k}^B = U_{\bf k}^\dag H_{\bf k} U_{\bf k}$, is diagonal
\begin{align}
  H_{\bf k}^B &=
  \begin{bmatrix}
  e_1({\bf k}) & 0 & 0 & 0\\
  0 & e_2({\bf k}) & 0 & 0\\
  0 & 0 & e_3({\bf k}) & 0\\
  0 & 0 & 0 & e_4({\bf k})
  \end{bmatrix},
  \label{eq:HkB}
\end{align}
\noindent where $e_1({\bf k})$, $e_2({\bf k})$, $e_3({\bf k})$, and $e_4({\bf k})$ are the four bands, and $U_{\bf k}$ is the rotation matrix to go from the orbital basis to the band basis. Extended Data
Fig.~\ref{fig:hoppings}b shows the resulting bands along high-symmetry directions, with colours indicating the orbital character. Three bands cross the Fermi level and form the $\alpha$, $\beta$, and $\gamma$ Fermi-surface sheets, while the fourth band lies entirely above it.

\subsubsection*{Raman vertices}
We compute the Raman vertices in the nonresonant effective-mass approximation\cite{Devereaux2007}, in which they are obtained from the second derivatives of the Hamiltonian with respect to momentum. In the orbital basis, they are the $4\times 4$ matrices
\begin{align}
R_{\bf k}^\gamma &= \left(\frac{\partial^2}{\partial k_x^2} \pm \frac{\partial^2}{\partial k_y^2}\right)H_{\bf k}
\end{align}
for $\gamma=A_{1g}$ ($+$) and $\gamma=B_{1g}$ ($-$), and
\begin{align}
R_{\bf k}^\gamma &= 2 \left(\frac{\partial^2}{\partial k_x\partial k_y}\right)H_{\bf k}
\end{align}
for $\gamma=B_{2g}$. Since only the next-nearest-neighbour terms $4t_{2}^{x/z}\cos k_x\cos k_y$ in $H_{\bf k}$ depend on both $k_x$ and $k_y$, the $B_{2g}$ vertex arises solely from the small hoppings $t_{2}^{x/z}$ and is therefore weak on all sheets. Because $H_{\bf k}$ is a matrix in orbital and layer space, the vertices contain both intraorbital and interorbital elements. They are transformed to the band basis below.

\subsubsection*{Order parameter}
We describe the pairing by the superconducting order parameter $\Delta$, a $4\times 4$ matrix in the same basis as $H_{\bf k}$, since electrons in the same or in different orbitals, and in the same or in different layers, can pair (see, e.g., Extended Data Fig.~\ref{fig:gapsorb}a). The gaps on the individual bands, which determine the pair-breaking energies, are obtained by transforming $\Delta$ to the band basis (see below and section `\hyperref[meth:gaps]{Gap structure of the $s_\pm$ state}'). Since the two layers are equivalent, $\Delta$ has the block form\cite{Bejas2026,Zhan2026,Zhan2026npj}
\begin{align}
  \Delta&=
  \begin{bmatrix}
  \Delta_{ia} & \Delta_{ie} \\
  \Delta_{ie} & \Delta_{ia}
  \end{bmatrix},
  \label{eq:Delta}
\end{align}
where the $2\times 2$ blocks $\Delta_{ia}$ and $\Delta_{ie}$ describe pairing within a layer (intralayer, $ia$) and between the two layers (interlayer, $ie$), respectively. The intralayer block
\begin{align}
  \Delta_{ia} &=
  \begin{bmatrix}
  \Delta_{x} & \Delta_{xz} \\
  \Delta_{xz} & \Delta_{z}
  \end{bmatrix}
  \label{eq:gaporb}
\end{align}
contains the intraorbital elements $\Delta_{x}$ and $\Delta_{z}$ of the $3d_{x^2-y^2}$ ($x$) and $3d_{z^2}$ ($z$) orbitals and the interorbital element $\Delta_{xz}$. The interlayer block $\Delta_{ie}$ has the same form, with components between orbitals in different 
layers. In the following, we refer to the elements of $\Delta$ as pairing amplitudes.

We consider five pairing states, shown in Extended Data Fig.~\ref{fig:gapsorb}: $s_\pm$ and $s_{++}$ (a), $s$ (b),
the interorbital $d$-wave state $d_{xz}$ (c), named after its amplitude $\Delta_{xz}$ between the $3d_{x^2-y^2}$ and $3d_{z^2}$ orbitals, and the cuprate-like $d$-wave state $d$ (d)\cite{Yang2023,Sakakibara2024,Lu2024,Zhan2025,Gu2025,Jiang2024,Fan2024,Zhan2026npj,ZhangY2024NC,LiuYB2023,YangYF2023,Qu2024,Maier2026npj,Lechermann2023,Duan2025}. Both $d$-wave states have $d_{x^2-y^2}$ ($B_{1g}$) symmetry and differ in their orbital structure. The main text focuses on the $s_\pm$ state, and the other states are compared with it in section `\hyperref[ed:pairing]{Calculated Raman response of alternative pairing states}'. For each of them, the figure indicates which pairing amplitudes are nonzero, and Extended Data Table~\ref{tab:gaps} lists their values. All pairing amplitudes are independent of momentum, except for the cuprate-like $d$ state, whose form factor is given in the table. For the $s_\pm$ state (Extended Data Fig.~\ref{fig:gapsorb}a)\cite{Bejas2026,Zhan2026}, the two blocks are
\begin{align}
  \Delta_{ia} &=
  \begin{bmatrix}
  \Delta_{x} & 0 \\
  0 & \Delta_{z}
  \end{bmatrix}
  \label{eq:gaporbia}
\end{align}
and
\begin{align}
  \Delta_{ie} &=
  \begin{bmatrix}
  \Delta_{x}^{\perp} & 0 \\
  0 & \Delta_{z}^{\perp}
  \end{bmatrix}.
  \label{eq:gaporbie}
\end{align}
Since these amplitudes do not depend on the in-plane momentum, the intralayer amplitudes $\Delta_{x}$ and $\Delta_{z}$ describe on-site pairing, and the interlayer amplitudes $\Delta_{x}^{\perp}$ and $\Delta_{z}^{\perp}$ describe pairing between the two vertically stacked Ni sites of the bilayer. For a compact notation, used also in the main text, we collect these four amplitudes in
\begin{align}
  \Delta'&=(\Delta_{x},\Delta_{z},\Delta_{x}^{\perp},\Delta_{z}^{\perp}),
\label{eq:gaporbp}
\end{align}
which parametrizes both the $s_\pm$ and the $s_{++}$ state. The two states differ only in the values of the amplitudes (Extended Data Table~\ref{tab:gaps}). For the $s_\pm$ state, the gap on the $\beta$ sheet has the opposite sign to that on the $\alpha$ and $\gamma$ sheets, whereas for the $s_{++}$ state the gaps on all three sheets have the same sign. The relation between the pairing amplitudes and the gaps on the Fermi-surface sheets is derived in section `\hyperref[meth:gaps]{Gap structure of the $s_\pm$ state}'.
The $s$ state is the special case $\Delta_{x}^{\perp}=\Delta_{z}^{\perp}=0$ of $\Delta'$.
The interorbital $d_{xz}$ and cuprate-like $d$ states,
in contrast, involve the interorbital amplitude $\Delta_{xz}$ or a momentum-dependent $\Delta_{x}$, respectively, and are therefore not described by $\Delta'$.

\subsubsection*{Raman response}
For the calculation in the superconducting state, we introduce the Nambu spinor in the band basis
\begin{align}
{\Psi_{\bf k}^B}^\dagger={}&(c^\dagger_{1,{\bf k}\uparrow}, c^\dagger_{2,{\bf k}\uparrow},c^\dagger_{3,{\bf k}\uparrow}, c^\dagger_{4,{\bf k}\uparrow}, \nonumber\\
&\phantom{(}c_{1,-{\bf k}\downarrow}, c_{2,-{\bf k}\downarrow},c_{3,-{\bf k}\downarrow}, c_{4,-{\bf k}\downarrow}),
\end{align}
where $c^\dagger_{n,{\bf k}\sigma}$ creates an electron in band $n=1,\dots,4$ with momentum ${\bf k}$ and spin $\sigma$. The Raman vertices and the order parameter are transformed to the band basis as $R^{\gamma,B}_{\bf k} = U_{\bf k}^\dag R^\gamma_{\bf k} U_{\bf k}$ and $\Delta^B_{\bf k} = U_{\bf k}^\dag \Delta U_{\bf k}$. We neglect interband pairing, assuming that, for gaps small compared with the band splittings, Cooper pairing takes place only between electrons in the same band, and therefore keep only the diagonal elements of $\Delta^B_{\bf k}$. Using the full $\Delta^B_{\bf k}$ leads only to minor differences\cite{Bejas2026}. 

In this Nambu basis, the inverse Green's function is
\begin{align}
  G^{-1}({\bf k}, i\nu_n)=
i\nu_n \mathrm{I} -
		\tau_3
		\otimes
        H_{\bf k}^B
        -
        \tau_1
		\otimes
		\Delta^B_{\bf k} ,
  \label{eq:Green}
\end{align}
where $\mathrm{I}$ is the $8\times 8$ identity matrix, $\tau_1$ and $\tau_3$ are Pauli matrices acting in Nambu space, and $\nu_n$ is a fermionic Matsubara frequency. Up to a constant prefactor, the Raman response in the symmetry channel $\gamma$ is
\begin{align}
 \chi^\gamma(i\omega_n) ={}&
 -\sum_{{\bf k},i\nu_n}
 \mathrm{Tr}\bigl\{ [\tau_3 \otimes R^{\gamma,B}_{\bf k}] G({\bf k},i\nu_n) \nonumber\\
 &\qquad\times [\tau_3 \otimes R^{\gamma,B}_{\bf k}] G({\bf k},i\nu_n+i\omega_n) \bigr\},
\label{eq:fullRaman}
\end{align}
where $\omega_n$ is a bosonic Matsubara frequency. The calculated Raman response, which is compared with the measured $R\chi''$, is the imaginary part of $\chi^\gamma$ after the analytic continuation $i\omega_n \rightarrow \omega + i\Gamma$ (see Refs.~\citenum{Bejas2026,Zhan2026}). We use a small but finite broadening $\Gamma$, which accounts phenomenologically for experimental resolution and quasiparticle damping, with the values given in the respective figure captions. Vertex corrections arising from final-state interactions between the two quasiparticles of a broken Cooper pair, which can give rise to collective modes such as Bardasis-Schrieffer excitons\cite{Devereaux2007,Boehm2014}, are not included. We neglect long-range Coulomb screening of the $A_{1g}$ response, since strong screening is not expected for the Fermi surface of the present model (section `\hyperref[ed:screening]{Absence of screening of the $A_{1g}$ response}').

To separate the pair-breaking response from interband contributions, Extended Data Fig.~\ref{fig:Ramannormal} shows the response obtained from Eq.~(\ref{eq:fullRaman}) with $\Delta=0$. It contains only interband transitions, which set in above about $3500\,\mathrm{cm}^{-1}$, well above the pair-breaking energies discussed here.

The insets of Fig.~\ref{fig:2}e-g show the squared intraband Raman vertices $|R^{\gamma,B}_{nn}({\bf k})|^2$, the diagonal elements of $R^{\gamma,B}_{\bf k}$, evaluated on the Fermi-surface sheet formed by band $n$, where $e_n({\bf k})=0$. Since the pair-breaking peaks lie far below the interband transitions, they arise mainly from these intraband vertices.

\subsection*{Gap structure of the $s_\pm$ state}\phantomsection
\refstepcounter{section}\label{meth:gaps}

The calculation of the Raman response (Eq.~(\ref{eq:fullRaman})) in sections `\hyperref[meth:calc]{Raman response calculations}' and `\hyperref[ed:pairing]{Calculated Raman response of alternative pairing states}' takes the pairing amplitudes of the order parameter in the orbital basis (Extended Data Table~\ref{tab:gaps}) as input, whereas the positions of the pair-breaking peaks are set by the gaps on the Fermi-surface sheets. These gaps are the diagonal elements of $\Delta^B_{\bf k}$ (section `\hyperref[meth:calc]{Raman response calculations}'). Since the transformation to the band basis depends on momentum, the gap on a given sheet cannot be read off directly from the amplitudes in Extended Data Table~\ref{tab:gaps}. Here, we evaluate it along the diagonal and axial directions, where it reduces to simple combinations of the pairing amplitudes. For each of the five pairing states, Extended Data Fig.~\ref{fig:Ramansymm} shows the calculated Raman response (a-e), the gap on the Fermi-surface sheets (f-j), and its dependence on the angle $\theta$ along the sheets (k-o), whose main features these expressions explain.

In the diagonal direction ($k_x = k_y$, $\theta = \pi/4$, with $\theta$ as defined in Extended Data Fig.~\ref{fig:Ramansymm}f), $V({\bf k})$ and $V'({\bf k})$ (Eqs.~(\ref{eq:V}) and (\ref{eq:Vp})) vanish, and the Hamiltonian $H_{\bf k}$ (Eq.~(\ref{eq:Hk})) becomes diagonal in the bonding and antibonding (even and odd) combinations of the $x$ and $z$ orbitals in layers $1$ and $2$\cite{LiuYB2026}. The order parameter $\Delta$ (Eq.~(\ref{eq:Delta})) is also diagonal in these combinations for all pairing states considered here, except for the interorbital $d_{xz}$ state.
In the diagonal direction, the $\alpha$ and $\beta$ sheets arise from the bonding and antibonding $x$ combinations, respectively, and the $\gamma$ sheet from the bonding $z$ combination. The gaps on the $\alpha$, $\beta$, and $\gamma$ sheets at $\theta = \pi/4$ are therefore
$\Delta_{x} + \Delta_{x}^{\perp}$, $\Delta_{x} - \Delta_{x}^{\perp}$, and $\Delta_{z} + \Delta_{z}^{\perp}$, respectively. These expressions contain only the four amplitudes collected in $\Delta'$ (Eq.~(\ref{eq:gaporbp})). For the $s_\pm$ state, they give $2.6$, $-6.2$, and $5.3\,\mathrm{meV}$ on the $\alpha$, $\beta$, and $\gamma$ sheets, so that only the gap on the $\beta$ sheet has the opposite sign.

As an example, the full order parameter of the $s_\pm$ state (Extended Data Table~\ref{tab:gaps}) is
\begin{align}
  \Delta =
  \begin{bmatrix}
  -1.8 & 0 & 4.4 & 0 \\
  0 & -6.5 & 0 & 11.8 \\
  4.4 & 0 & -1.8 & 0 \\
  0 & 11.8 & 0 & -6.5
  \end{bmatrix}\,\mathrm{meV}
  \label{eq:Deltaspm}
\end{align}
in the basis $(x_1, z_1, x_2, z_2)$, where the indices $1$ and $2$ denote the layers. Along the diagonal direction, the transformation to the bonding and antibonding combinations $(x_1 \pm x_2)/\sqrt{2}$ and $(z_1 \pm z_2)/\sqrt{2}$ makes $\Delta$ diagonal,
\begin{align}
  \Delta^B = \mathrm{diag}(2.6,\, 5.3,\, -6.2,\, -18.3)\,\mathrm{meV},
\end{align}
where the entries belong to the bonding $x$ ($\alpha$), bonding $z$ ($\gamma$), antibonding $x$ ($\beta$), and antibonding $z$ combinations, respectively. The antibonding $z$ band does not cross the Fermi level, so that its gap of $-18.3\,\mathrm{meV}$ does not contribute to the pair-breaking peaks. The gaps of the other considered pairing states along the diagonal direction are discussed in section `\hyperref[ed:pairing]{Calculated Raman response of alternative pairing states}'.

In the axial direction ($\theta = 0$), the $\gamma$ sheet still arises mainly from the bonding $z$ combination, so that, for all states except the interorbital $d_{xz}$ state,
its gap is nearly constant along the sheet (Extended Data Fig.~\ref{fig:Ramansymm}k-m,o). The $\alpha$ and $\beta$ sheets, in contrast, mix the $x$ and $z$ combinations, the bonding ones for $\alpha$ and the antibonding ones for $\beta$. At $\theta = 0$, the eigenvector of the band forming the $\alpha$ sheet has the components $0.57$ and $0.42$ on the $x$ and $z$ orbitals of each layer, respectively, so that, for all pairing states except the interorbital $d_{xz}$ state,
the gap on the $\alpha$ sheet is $2[0.57^2 (\Delta_{x} + \Delta_{x}^{\perp}) + 0.42^2 (\Delta_{z} + \Delta_{z}^{\perp})]$. Similarly, the gap on the $\beta$ sheet at $\theta = 0$ is $2[0.54^2 (\Delta_{x} - \Delta_{x}^{\perp}) + 0.45^2 (\Delta_{z} - \Delta_{z}^{\perp})]$. For the cuprate-like $d$ state,
$\Delta_{x}$ in these expressions is evaluated at the respective Fermi momentum. The 
coefficients are the components of the eigenvector of $H_{\bf k}$ (Eq.~(\ref{eq:Hk})) for the respective band at $\theta = 0$, and the gaps follow from projecting $\Delta$ (Eq.~(\ref{eq:Delta})) onto this eigenvector. For the $s_\pm$ state, the gaps on the $\alpha$ and $\beta$ sheets at $\theta = 0$ are thus about $3.6$ and $-11\,\mathrm{meV}$. The $\beta$ sheet therefore carries the largest gap magnitude, with its maximum along the axial direction, and this gap sets the main pair-breaking peak (Extended Data Fig.~\ref{fig:Ramansymm}a,f,k). A dominant gap on the $\gamma$ sheet around the zone corner, to which light couples only weakly in the $B_{1g}$ channel (Fig.~\ref{fig:2}f, inset), would instead make the $A_{1g}$ response dominate, in contrast to the measured peaks of comparable intensity with $B_{1g}$ slightly exceeding $A_{1g}$. Since the gaps on the $\alpha$ and $\gamma$ sheets are set by the sums of the on-site and interlayer amplitudes and the gap on the $\beta$ sheet by their differences, placing the largest gap on $\beta$ requires opposite signs of the two, as found in pairing calculations for the bilayer nickelates\cite{Zhan2025,Zhan2026npj,Gu2025}. Equal signs would instead place the largest gap on $\alpha$ and $\gamma$, where light couples only weakly in the $B_{1g}$ channel, contrary to the strong measured $B_{1g}$ peak. In an alternative pairing mechanism, mediated by excitations of localized interlayer $3d_{z^2}$ spin singlets\cite{Khaliullin2026}, the larger gap appears on the $\alpha$ sheet around the zone centre and not on the $\beta$ sheet\cite{LiuH2026}.

The $s_\pm$ states in Fig.~\ref{fig:2} are parametrized by $\Delta'$ (Eq.~(\ref{eq:gaporbp})). An idealized choice that reflects the relative weights of the pairing amplitudes is $\Delta'(3)=10.5\,(-0.25,-0.50,0.50,1.00)\,\mathrm{meV}$, in which each $3d_{x^2-y^2}$ amplitude is half as large as the corresponding $3d_{z^2}$ amplitude, and each on-site amplitude is half as large as the corresponding interlayer amplitude and of opposite sign. In our main scenario, we adjust these amplitudes to $\Delta'(1)=10.5\,(-0.17,-0.62,0.42,1.12)\,\mathrm{meV}$, which leaves the maximum gap unchanged, increases the anisotropy of the $\beta$ gap and gives the closest match to the measured lineshape. The alternative state $\Delta'(2)=10.5\,(-0.41,-0.22,0.66,0.73)\,\mathrm{meV}$ yields a nearly isotropic $\beta$ gap. For $\Delta'(4)=10.5\,(0.13,-1.08,0.13,1.58)\,\mathrm{meV}$, $\Delta_{x}=\Delta_{x}^{\perp}$, so that the $\beta$ gap vanishes on the zone diagonal. This node is accidental, since it follows from the choice of amplitudes rather than from the symmetry of the pairing state, and it occurs on the $\beta$ sheet only, whereas the symmetry-imposed nodes of the interorbital $d_{xz}$ and cuprate-like $d$ states appear on all three sheets (Extended Data Fig.~\ref{fig:Ramansymm}n,o). The amplitudes of all four states are listed in Extended Data Table~\ref{tab:gaps}.

\subsection*{Extended data}

\subsubsection*{Analysis of spectra}\phantomsection
\refstepcounter{section}\label{ed:fits}

Besides the response of the sample, our high-pressure spectra contain a low-energy background that rises steeply towards zero energy below about $100\,\mathrm{cm}^{-1}$. Supplementary Fig.~\supplink{2} shows this background for three crystals at about $20\,\mathrm{GPa}$ at $20$ and $100\,\mathrm{K}$. It is strongest for crystal~2 and weakest for crystal~1, whereas above about $150\,\mathrm{cm}^{-1}$ the spectra of all crystals nearly coincide. Because the background varies significantly between our measurements of different crystals, we attribute it to an artefact of the high-pressure measurement rather than to intrinsic scattering of the sample. Specifically, we find that the strength of the background correlates with how flat the crystal surface is and how closely the surface lies parallel to the diamond culet, which supports this attribution. We therefore do not analyse spectral features below about $100\,\mathrm{cm}^{-1}$.

We further evaluated whether the sample spectra contain contributions from the pressure-transmitting medium (PTM), nitrogen, which is solid at the pressures of our experiment. In measurements of the pure PTM at about $20\,\mathrm{GPa}$ on a spot next to the sample, we observe several relatively sharp lines in the low-energy Raman spectrum (Supplementary Fig.~\supplink{3}b). These lines remain essentially unchanged between $20$ and $60\,\mathrm{K}$, the temperature range in which the spectra of the sample change strongly and the pair-breaking peak develops. The PTM also shows no line near $150\,\mathrm{cm}^{-1}$ and cannot account for the feature at this energy (section `\hyperref[ed:assignment]{Assignment of spectral features}'). Although minor contributions of the PTM to the sample spectra cannot be excluded, neither the low-energy background nor the PTM can account for the broad, temperature-dependent pair-breaking peak, which therefore originates from the sample.

We analyse the pair-breaking peak in the difference spectra of Figs.~\ref{fig:1}d-f and \ref{fig:2}h-j, taken relative to $100\,\mathrm{K}$, a temperature above all reported superconducting transitions. In these spectra, contributions that do not change on cooling, such as most of the $218\,\mathrm{cm}^{-1}$ phonon intensity, essentially cancel. At $0$ and $8.7\,\mathrm{GPa}$, the subtraction also removes most of the phonon intensity, so that possible broad changes in spectral weight beneath the phonons become visible. For the subtraction, each spectrum was shifted in vertical direction and then the $100\,\mathrm{K}$ spectrum was subtracted.

Phonon features were fitted with Voigt profiles, which result from a convolution of the intrinsic Lorentzian lineshape with the Gaussian spectrometer resolution of $1.5\,\mathrm{cm}^{-1}$. The temperature-dependent difference spectra at $21.7\,\mathrm{GPa}$ (Fig.~\ref{fig:1}f) were fitted with a simplified model, the sum of Voigt profiles for the pair-breaking peak and for the component near $150\,\mathrm{cm}^{-1}$ and a linear background, because these unpolarized spectra combine several symmetry channels and the peak shape may change with temperature. The polarization-resolved difference spectra at $20\,\mathrm{K}$ (Fig.~\ref{fig:2}h-j) were fitted with the sum of the calculated response of the $s_{\pm}$ state for $\Delta'(1)$, a Voigt profile for the component near $150\,\mathrm{cm}^{-1}$, an exponential low-energy tail that accounts for the remainder of the low-energy background described above, and a constant background. Representative examples of the decomposition of the spectra into their components are given in Extended Data Fig.~\ref{fig:fourchannels}b,c, which show symmetry-resolved spectra of crystal~2 at $20\,\mathrm{K}$. These spectra are modelled by the sum of the calculated response of the $s_{\pm}$ state for $\Delta'(1)$ for the pair-breaking peak, as in Fig.~\ref{fig:2}h-j, Voigt profiles for the feature near $150\,\mathrm{cm}^{-1}$ and the phonon near $218\,\mathrm{cm}^{-1}$, a low-energy tail and background profiles. The fitted intensities of the $218\,\mathrm{cm}^{-1}$ phonon allow a cross-check of the selection rules (section `\hyperref[ed:selection]{Applicability of polarization selection rules}').

\subsubsection*{Consistency across sample spots, crystals and excitation wavelengths}\phantomsection
\refstepcounter{section}\label{ed:reproducibility}

Extended Data Fig.~\ref{fig:raw} shows the Raman response $R\chi''$ from which the difference spectra in Figs.~\ref{fig:1}d-f are obtained. At $0$ and $8.7\,\mathrm{GPa}$, the spectra change little between $100\,\mathrm{K}$ and the lowest temperature. The corresponding difference spectra in Figs.~\ref{fig:1}d,e mostly show sharp, derivative-like features at the phonon energies, which reflect the hardening and sharpening of the phonons on cooling, and a weak increase of spectral weight towards the lowest energies, possibly from low-energy spin fluctuations\cite{Kretzschmar2016} in the absence of the density-wave order reported for La$_3$Ni$_2$O$_7$\cite{Gim2026,He2026}. At $21.7\,\mathrm{GPa}$, the emergence of spectral weight near $200\,\mathrm{cm}^{-1}$ below $60\,\mathrm{K}$ is evident both before and after the subtraction. To verify that the pair-breaking peak is reproducible across samples, given the sample-to-sample variations of superconductivity reported for Ruddlesden-Popper nickelate crystals under pressure\cite{Puphal2026NRP,ZhouY2025,Guo2025,Mandyam2026,ChenX2025}, Supplementary Fig.~\supplink{1}a compares high-pressure measurements on three different crystals at pressures between $21$ and $21.7\,\mathrm{GPa}$. The peak near $190$-$200\,\mathrm{cm}^{-1}$ appears in all three crystals at a similar energy. The additional feature near $150\,\mathrm{cm}^{-1}$ is pronounced in crystals~2 and 3 but considerably weaker in crystal~1. Possible origins of this crystal dependence are discussed in section `\hyperref[ed:assignment]{Assignment of spectral features}'. Spectra recorded on two spots of crystal~2 nearly coincide, including the region of the pair-breaking peak and the feature near $150\,\mathrm{cm}^{-1}$ (Supplementary Fig.~\supplink{1}b).

To test whether a different excitation energy changes the Raman response through resonance effects, and to exclude luminescence, which appears at a fixed absolute wavelength, Supplementary Fig.~\supplink{1}a also includes a measurement on crystal~2 with an excitation wavelength of $532\,\mathrm{nm}$. The pair-breaking peak appears at the same Raman shift and with a similar lineshape as with $632.8\,\mathrm{nm}$ excitation, which rules out a luminescence origin of the peak. No resonant enhancement of the peak is observed. In this measurement, neither the $A_{1g}$ phonon near $218\,\mathrm{cm}^{-1}$ nor any other phonon of the high-pressure phase is resolved. These phonons are weak already with $632.8\,\mathrm{nm}$ excitation (Fig.~\ref{fig:1}c), and their absence with $532\,\mathrm{nm}$ excitation is plausible, given that phonon intensities can depend on the excitation wavelength through resonance with interband transitions. Furthermore, the noise level of this measurement is higher. The feature near $150\,\mathrm{cm}^{-1}$ is likewise absent in the $532\,\mathrm{nm}$ measurement. Given its pronounced intensity with $632.8\,\mathrm{nm}$ excitation on the same crystal, this absence cannot be attributed to the noise level but highlights that the intensity of the feature might depend on the excitation wavelength.

These measurements show that the pair-breaking peak appears both before and after the subtraction, at a similar energy on different spots and crystals, and with both excitation wavelengths. Together with the absence of corresponding lines in the pressure-transmitting medium (section `\hyperref[ed:fits]{Analysis of spectra}'), they establish the peak as an intrinsic and reproducible property of La$_2$SmNi$_2$O$_7$ in its high-pressure phase.

\subsubsection*{Assignment of spectral features}\phantomsection
\refstepcounter{section}\label{ed:assignment}

This section discusses the phonons in the room-temperature spectra of Fig.~\ref{fig:1}c and the assignment of the features near $218$ and $150\,\mathrm{cm}^{-1}$ in the high-pressure phase. Raman studies of La$_3$Ni$_2$O$_7$ analysed the low-pressure phase with octahedral tilts in the space group $Amam$ and reported that its dominant phonons harden, broaden and lose intensity with increasing pressure\cite{ZhangH2025v1,Michon2026}. In an intermediate pressure range, this phase coexists with a phase without octahedral tilts, for which the space groups $Fmmm$ and $I4/mmm$ have been discussed, and above about $15\,\mathrm{GPa}$ at room temperature only the latter remains\cite{ZhangH2025v1,Michon2026}, consistent with the orthorhombic-to-tetragonal transition of La$_3$Ni$_2$O$_7$ observed by x-ray diffraction\cite{XuM2026}. For La$_2$SmNi$_2$O$_7$, x-ray diffraction detected a structural transition to tetragonal $I4/mmm$ near $18\,\mathrm{GPa}$ at room temperature\cite{LiBulk,Huang2026} (Extended Data Fig.~\ref{fig:raw}a,b and section `\hyperref[meth:growth]{Sample growth and characterization}'), whereas high-pressure Raman data have not been reported to the best of our knowledge. In our Raman spectra, we find that up to at least $13.5\,\mathrm{GPa}$, the dominant phonons near $380$-$430$ and $570$-$600\,\mathrm{cm}^{-1}$ harden, broaden and lose intensity, and at $21.7\,\mathrm{GPa}$ they are absent (Fig.~\ref{fig:1}c). In the high-pressure phase, the mode near $218\,\mathrm{cm}^{-1}$ (Fig.~\ref{fig:1}c, inset) has an asymmetric lineshape with a shoulder on its low-energy side, similar to the asymmetry of the mode observed in La$_3$Ni$_2$O$_7$ at a similar pressure and at room temperature\cite{ZhangH2025v1}. A feature near $150\,\mathrm{cm}^{-1}$ is present already at room temperature. Its intensity gain below $T_c^{\mathrm{dia}}$ (Fig.~\ref{fig:1}f) is reminiscent of the superconductivity-induced renormalization of phonons with energies below $2\Delta$\cite{Zeyher1990}.

To assign these features, we first consider the Raman-active phonons of the two structures. In the monoclinic structure at ambient pressure, with space group $P2_1/m$ (No.~11, point group $C_{2h}$) and the twofold axis along $b$ (Extended Data Fig.~\ref{fig:raw}a)\cite{LiBulk}, the Raman-active phonons have $A_g$ and $B_g$ symmetry. Factor-group analysis of the tetragonal $I4/mmm$ structure (No.~139, point group $D_{4h}$, Extended Data Fig.~\ref{fig:raw}b) gives $4A_{1g} + B_{1g} + 5E_g$ Raman-active phonons, so the $B_{2g}$ channel contains no phonon. The Raman tensors of the $D_{4h}$ point group are
\begin{align}
&A_{1g}\!:\begin{pmatrix} a & 0 & 0\\ 0 & a & 0\\ 0 & 0 & b \end{pmatrix},\quad
B_{1g}\!:\begin{pmatrix} c & 0 & 0\\ 0 & -c & 0\\ 0 & 0 & 0 \end{pmatrix}, \nonumber\\
&B_{2g}\!:\begin{pmatrix} 0 & d & 0\\ d & 0 & 0\\ 0 & 0 & 0 \end{pmatrix}, \nonumber\\
&E_{g}\!:\begin{pmatrix} 0 & 0 & 0\\ 0 & 0 & e\\ 0 & e & 0 \end{pmatrix},\
\begin{pmatrix} 0 & 0 & -e\\ 0 & 0 & 0\\ -e & 0 & 0 \end{pmatrix},
\label{eq:tensors}
\end{align}
where the two $E_g$ tensors belong to the two partners of the doubly degenerate $E_g$ representation, $x$ and $y$ are along the Ni-O bonds, and $z$ is along the $c$ axis. Since the light propagates along $z$ in our backscattering geometry, only the $xx$, $yy$, and $xy$ elements contribute, so that the $E_g$ modes are forbidden.

The phonon calculation for the $I4/mmm$ structure (section `\hyperref[meth:phonons]{Phonon calculations}') yields the same set of Raman-active modes, with the frequencies listed in Extended Data Table~\ref{A.5}. We assign the mode observed at $218\,\mathrm{cm}^{-1}$ at $21.2\,\mathrm{GPa}$ to the calculated $A_{1g}$ mode at $207.7\,\mathrm{cm}^{-1}$, consisting mainly of displacements of the La ions along the $c$ axis. The deviation of about $5\%$ lies within the typical accuracy of such calculations. In addition, the calculation is performed for La$_3$Ni$_2$O$_7$ and does not include Sm. The net effect of its larger mass and smaller ionic radius on the frequency may add to the uncertainty and contribute to the deviation. We note that Ref.~\citenum{ZhangH2025v1} obtained a frequency of $213.2\,\mathrm{cm}^{-1}$ for a mode with the same displacement pattern in a calculation for $I4/mmm$ La$_3$Ni$_2$O$_7$.

A possible origin of the feature near $150\,\mathrm{cm}^{-1}$ is a phonon that becomes Raman active through a local lowering of the symmetry. Such a lowering can arise from non-hydrostatic strain or from possible Sm/La disorder on the rare-earth sites. Under non-hydrostatic conditions, the stress in a diamond anvil cell is inhomogeneous and contains shear components\cite{Mandyam2026}. The resulting strain gradients break the inversion symmetry locally, and uniaxial and shear strain can lower the symmetry further. A random distribution of Sm and La on the rare-earth sites would likewise remove the inversion centre and further symmetry elements locally. Oxygen vacancies, which in La$_3$Ni$_2$O$_{7-\delta}$ occupy predominantly the inner apical sites and are distributed inhomogeneously\cite{Dong2024}, are a further possible source of local symmetry lowering. The degree of local distortion can differ between crystals, in line with the crystal dependence of the intensity of the feature.

Regarding the phonons that could become Raman active in this way, the calculation for $I4/mmm$ La$_3$Ni$_2$O$_7$ yields no Raman-active mode near $150\,\mathrm{cm}^{-1}$ that is allowed in our scattering geometry, but infrared-active $A_{2u}$ and $E_u$ modes lie at nearby energies (section `\hyperref[meth:phonons]{Phonon calculations}'). In the $D_{4h}$ point group of the $I4/mmm$ structure, these modes are Raman inactive because they are odd under inversion. A local breaking of the inversion symmetry makes them Raman active, and the symmetry channels to which they contribute depend on which other symmetry elements, such as the fourfold axis along $c$, are retained locally. The $150\,\mathrm{cm}^{-1}$ feature is strongest in the $A_{1g}$ channel, weaker in the $B_{1g}$ channel and absent in the $B_{2g}$ channel (Extended Data Fig.~\ref{fig:fourchannels}b,c). This pattern is consistent with an $A_{2u}$ mode. If the fourfold axis along $c$ is retained, as for a local symmetry $C_{4v}$, the $A_{2u}$ modes acquire diagonal Raman tensor elements and contribute to the $A_{1g}$ channel (Eq.~(\ref{eq:tensors})). The observed intensity in the $B_{1g}$ channel might then arise from polarization leakage. If this intensity is instead intrinsic, it requires an additional local orthorhombic distortion that makes the two Ni-O bond directions inequivalent. Such a distortion gives the Raman tensor of the mode derived from $A_{2u}$ unequal $xx$ and $yy$ elements, which contribute to the $B_{1g}$ channel. A distortion along the diagonals between the Ni-O bonds, as in the space group $Fmmm$, would lead to intensity in the $B_{2g}$ channel instead, which is not observed.

The $E_u$ modes contribute to the measured $A_{1g}$, $B_{1g}$ and $B_{2g}$ channels only if the local symmetry also lacks the twofold rotation axis along $c$. Their Raman tensors then generally contain $xy$ elements as well, so that the absence of intensity in the $B_{2g}$ channel limits these elements to small values but does not exclude an $E_u$ origin. Modes derived from $E_g$, which are Raman active but forbidden in our scattering geometry, likewise acquire $xy$ elements under such a lowering. A small tilt of the $c$ axis away from the propagation direction, or the focusing cone of the objective, would admit $E_g$ intensity through the $xz$ and $yz$ elements, but in equal amounts in the $B_{1g}$ and $B_{2g}$ channels, so that the absence of the feature in the $B_{2g}$ channel rules out this route.

Such an activated phonon could also account for the absence of the feature with $532\,\mathrm{nm}$ excitation if its intensity is resonantly enhanced for $632.8\,\mathrm{nm}$ excitation. Alternatively, the feature may arise from a crystal-field excitation of Sm$^{3+}$. Since the feature is present already at room temperature and is described by a separate component in the fits, its origin does not affect the analysis of the pair-breaking peak.

\subsubsection*{Applicability of polarization selection rules}\phantomsection
\refstepcounter{section}\label{ed:selection}

The symmetry-resolved spectra in Fig.~\ref{fig:2} are combinations of spectra measured in four polarization configurations, which are shown at $20$ and $100\,\mathrm{K}$ in Extended Data Fig.~\ref{fig:four_polarization_channels}. In the $D_{4h}$ point group of the $I4/mmm$ structure (Eq.~(\ref{eq:tensors})), the $x'y'$ and $xy$ configurations select the $B_{1g}$ and $B_{2g}$ channels, respectively, whereas $xx$ contains $A_{1g}+B_{1g}$ and $x'x'$ contains $A_{1g}+B_{2g}$, so that the $A_{1g}$ response is obtained from $(x'x')-(xy)$ after a constant offset that matches the backgrounds of the two spectra. Contributions of $A_{2g}$ symmetry, which are allowed in the $x'y'$ and $xy$ configurations, are neglected. The $I4/mmm$ structure has no $A_{2g}$ phonons, and the electronic $A_{2g}$ vertex is antisymmetric in the light polarizations and therefore vanishes for nonresonant scattering in the effective-mass approximation, as in our calculation, where the vertices are second derivatives of the Hamiltonian\cite{Devereaux2007,Bejas2026}.

The symmetry analysis of the pair-breaking peak in Fig.~\ref{fig:2} requires a separation of the $A_{1g}$, $B_{1g}$ and $B_{2g}$ channels in measurements through the diamond anvils. It is known that this separation can be degraded by pressure-induced birefringence in the diamond anvils, which changes the polarization state of the light and can become increasingly pronounced with increasing pressure\cite{Goncharov2003,Auvray2021}. The magnitude of this effect depends on the experimental conditions, such as the stress distribution in the anvils\cite{Goncharov2003}, and therefore needs to be checked for each loading.

To determine to what extent the selection rules hold in our measurements, we use the phonon near $218\,\mathrm{cm}^{-1}$, whose symmetry follows from the phonon calculation independently of the polarization analysis. In the calculation for the $I4/mmm$ structure, the only Raman-active modes near this energy that are allowed in our scattering geometry are the $A_{1g}$ modes at $207.7$ and $252.0\,\mathrm{cm}^{-1}$, whereas the only $B_{1g}$ mode lies at $287.9\,\mathrm{cm}^{-1}$, no $B_{2g}$ mode exists, and the $E_g$ modes are forbidden. The observed mode at $218\,\mathrm{cm}^{-1}$ is therefore assigned to the $A_{1g}$ mode calculated at $207.7\,\mathrm{cm}^{-1}$ (section `\hyperref[meth:phonons]{Phonon calculations}'). However, the calculation places an infrared-active $E_u$ mode even closer, at $217.4\,\mathrm{cm}^{-1}$. This mode becomes Raman active in the measured channels only if a local lowering of the symmetry removes both the inversion centre and the twofold axis along $c$. In that case, it would generally also contribute to the $B_{2g}$ channel. Extended Data Fig.~\ref{fig:fourchannels}b,c shows, for two runs on crystal~2, that the mode at $218\,\mathrm{cm}^{-1}$ is strong in the $A_{1g}$ channel, reaches at most $20\%$ of this intensity in the $B_{1g}$ channel, and is below the detection limit in the $B_{2g}$ channel. The absence of the mode in the $B_{2g}$ channel thus supports the $A_{1g}$ assignment over an $E_u$ origin. Moreover, the $218\,\mathrm{cm}^{-1}$ phonon and the pair-breaking peak appear in the same spectra of run~2 (Extended Data Fig.~\ref{fig:fourchannels}b), so that the test of the selection rules applies directly to the data shown in Fig.~\ref{fig:2}h-j. 

The residual intensity in the $B_{1g}$ channel provides an upper limit for the polarization leakage. If part of this intensity were intrinsic, for instance owing to non-hydrostatic strain or possible Sm/La disorder making the two Ni-O bond directions locally inequivalent, the leakage would be smaller than this upper limit. Leakage of comparable magnitude from the $B_{1g}$ into the $A_{1g}$ channel would transfer at most about $20\%$ of the $B_{1g}$ pair-breaking intensity to the $A_{1g}$ channel. It therefore cannot account for the $A_{1g}$ pair-breaking response, whose intensity is comparable to that in the $B_{1g}$ channel (Fig.~\ref{fig:2}). Neither the phonon nor the strong pair-breaking response of the $A_{1g}$ and $B_{1g}$ channels appears in the $B_{2g}$ channel, which shows that leakage into this channel is also small. Conversely, leakage can reduce an intrinsic $B_{2g}$ response by at most the leakage fraction, so the absence of a pair-breaking peak in the $B_{2g}$ channel does not depend on the leakage level.

The phonon test does not depend on the assumed $I4/mmm$ structure. In an orthorhombic $Fmmm$ structure, the mode is of $A_g$ symmetry and remains forbidden in the $B_{1g}$ channel, and its absence in the $B_{2g}$ channel then also limits the orthorhombic anisotropy of its Raman tensor. For crystal~2, the polarization selection rules are therefore well preserved at about $20\,\mathrm{GPa}$.

\subsubsection*{Absence of screening of the $A_{1g}$ response}\phantomsection
\refstepcounter{section}\label{ed:screening}

The $A_{1g}$ Raman vertex can be divided into its average over the Fermi surface and the deviation from this average, with the average coupling to fluctuations of the total charge density. Long-range Coulomb interactions screen these fluctuations, so that only the deviation contributes to the measured $A_{1g}$ response\cite{Devereaux2007,Einzel1996}. The deviation is nonzero when the vertex varies along a Fermi-surface sheet\cite{Devereaux2007} or between sheets, as between the electron and hole pockets of multiband systems\cite{Boyd2009,sauer10} or between the bonding and antibonding sheets of a bilayer\cite{Devereaux1996}. In the cuprates, calculations including screening predict a much weaker $A_{1g}$ response than observed, and the origin of this discrepancy remains unsettled\cite{Devereaux2007,Venturini2000,Zeyher2002,Puviani2021}.

Ref.~\citenum{Bejas2026} calculated the screened $A_{1g}$ response for bilayer and one-orbital models of the nickelates. In these calculations, screening suppresses the response by more than two orders of magnitude for a small interlayer splitting, but only by about a factor of four for a large one, and it has a negligible effect in a single-layer two-orbital model. Ref.~\citenum{Bejas2026} attributes the strong screening for a small interlayer splitting to the two nearly circular Fermi-surface sheets around $\Gamma$, which resemble the Fermi surface of a free electron gas, for which the screened $A_{1g}$ response vanishes. The present model, which combines a large interlayer hopping $t^z_\perp$ with two orbitals and has Fermi-surface sheets centred at both $\Gamma$ and $(\pi,\pi)$, is far from this case. Strong screening is therefore not expected in our system, and any remaining screening is at most weak. We thus neglect screening in Eq.~(\ref{eq:fullRaman}).

The $A_{1g}$ pair-breaking response measured in our experiment is substantial, with an intensity comparable to that in the $B_{1g}$ channel (Fig.~\ref{fig:2}h,i), and polarization leakage cannot account for it (section `\hyperref[ed:selection]{Applicability of polarization selection rules}'). This is consistent with the absence of strong screening. In addition, the calculation without screening reproduces the measured ratio of the $B_{1g}$ and $A_{1g}$ intensities (Fig.~\ref{fig:2}e,f,h,i).

\subsubsection*{Calculated Raman response of alternative pairing states}\phantomsection
\refstepcounter{section}\label{ed:pairing}

In the main text, we focus on the $s_\pm$ state. Here, we compare it with the pairing states $s_{++}$, $s$, the interorbital $d$-wave state $d_{xz}$, and the cuprate-like $d$-wave state $d$\cite{Yang2023,Sakakibara2024,Lu2024,Zhan2025,Gu2025,Jiang2024,Fan2024,Zhan2026npj,Duan2025},
and discuss why $s_\pm$ is most consistent with the measured Raman lineshape, interaction-driven pairing, and the nodeless gap inferred from ARPES and STM on films. The respective pairing amplitudes are given in Extended Data Fig.~\ref{fig:gapsorb} and Extended Data Table~\ref{tab:gaps} (section `\hyperref[meth:calc]{Raman response calculations}'). For each state, the amplitudes are chosen such that the main peak lies near the measured peak energy, so that the states can be compared by their lineshape and polarization dependence. Extended Data Fig.~\ref{fig:Ramansymm}a-e shows the Raman response for each state. Raman spectra of $s_\pm$ and $d$-wave states have also been calculated with phenomenological gap functions on the Fermi surfaces\cite{WangZ2026}. For clarity, we use the small broadening $\Gamma=4\,\mathrm{cm}^{-1}$ for all states, so that the $s_\pm$ response in panel~a is sharper than in the main text. In all five states, the $B_{1g}$ response exceeds the $A_{1g}$ response and the $B_{2g}$ response is weak, so that the polarization dependence alone does not clearly discriminate between them. Extended Data Fig.~\ref{fig:Ramansymm}f-j and k-o show the gap on the Fermi-surface sheets and its angular dependence for each state.

The states differ in the calculated lineshape of the main pair-breaking peak. For $s_\pm$ (Extended Data Fig.~\ref{fig:Ramansymm}a), the response rises gradually and forms a narrow, nearly symmetric peak near $23\,\mathrm{meV}$. For the considered $s_{++}$ (Extended Data Fig.~\ref{fig:Ramansymm}b) and $s$ (Extended Data Fig.~\ref{fig:Ramansymm}c), the peak sets in with a steep edge on its low-energy side. For $s_{++}$, the peak is also considerably broader, with a shoulder at higher energy. In principle, both states can therefore be distinguished from $s_\pm$ by the lineshape, and the lineshape calculated for $s_\pm$ is more compatible with the experimentally observed peak, which favours a moderately anisotropic $\beta$ gap, similar to that reported in an ARPES study of films\cite{Shen2026}. In contrast to $s_\pm$, the gaps of $s_{++}$ and $s$ have the same sign on all Fermi-surface sheets. Their lineshapes reflect the gap magnitudes on the sheets. Along the diagonal direction, the gaps on the $\alpha$, $\gamma$, and $\beta$ sheets are $\Delta_{x} + \Delta_{x}^{\perp}$, $\Delta_{z} + \Delta_{z}^{\perp}$, and $\Delta_{x} - \Delta_{x}^{\perp}$ for all three $s$-wave states (section `\hyperref[meth:gaps]{Gap structure of the $s_\pm$ state}'), which gives $4.4$, $2.1$, and $13.0\,\mathrm{meV}$ for $s_{++}$ and $11.3$, $9.9$, and $11.3\,\mathrm{meV}$ for $s$.
The $s$ state contains only on-site pairing amplitudes of equal sign, which yield a nearly isotropic gap on all Fermi-surface sheets (Extended Data Fig.~\ref{fig:Ramansymm}h,m).

The considered $s_{++}$ state, however, represents a specific choice of pairing amplitudes. Reversing the sign of the $\beta$ gap of the $s_\pm$ state also yields an $s_{++}$ state, whose Raman spectra in all three symmetry channels would be essentially identical to those of $s_\pm$ (Extended Data Fig.~\ref{fig:Ramansymm}a), since the pair-breaking response is insensitive to the sign of the gap. The lineshape therefore constrains the gap magnitudes on the sheets, whereas a sign change of the gap is favoured on theoretical grounds, since electron-phonon coupling alone is predicted to be insufficient to drive superconductivity in pressurized La$_3$Ni$_2$O$_7$\cite{Zhan2025,Ouyang2024}, and interaction-driven pairing naturally favours a sign change of the gap\cite{Khaliullin2026}.

The situation is different for the interorbital $d_{xz}$ state
(Extended Data Fig.~\ref{fig:Ramansymm}d) and the cuprate-like $d$ state
(Extended Data Fig.~\ref{fig:Ramansymm}e). The $d$
state is constructed in analogy to the $d$-wave pairing in the cuprates\cite{Damascelli2003,Devereaux2007}. As in the cuprates, the pairing acts between nearest-neighbour sites within a layer, here only between $3d_{x^2-y^2}$ orbitals, and has the form factor $(\cos k_x-\cos k_y)/2$. Unlike in the single-band cuprates, the gap extends over three Fermi-surface sheets, and its magnitude on each sheet also depends on the $3d_{x^2-y^2}$ character of that sheet. The $d_{xz}$
state instead arises from on-site pairing between the $3d_{x^2-y^2}$ and $3d_{z^2}$ orbitals and has no counterpart in the single-band cuprates. For these two states, the calculated peak is nearly symmetric, as for $s_\pm$, so that they cannot be discarded in favour of $s_\pm$ on the basis of the lineshape.

The distinguishing feature is instead the angular dependence of the gap on the Fermi-surface sheets. For $s_\pm$ (Extended Data Fig.~\ref{fig:Ramansymm}f,k), the gaps do not change sign along the sheets and are nodeless along the diagonal. For the interorbital $d_{xz}$ and cuprate-like $d$ states
(Extended Data Fig.~\ref{fig:Ramansymm}i,j), in contrast, the gap changes sign along each Fermi-surface sheet and has a node along the diagonal direction, where the gaps on all sheets pass through zero at $\theta=\pi/4$ (Extended Data Fig.~\ref{fig:Ramansymm}n,o). On thin films that become superconducting at ambient pressure under compressive epitaxial strain\cite{Ko2025,Zhou2025,Liu2025NatMater,Zhou2026NSR}, most ARPES and STM studies indicate a nodeless gap\cite{Shen2026,Li2026,Miao2026,WangSTM2026,Liang2026STM}, consistent with $s_\pm$ but not with the diagonal nodes of the two $d$-wave states. Among the five states considered, $s_\pm$ is therefore most consistent with the measured lineshape, interaction-driven pairing and the spectroscopic results on films. Within the two-orbital model, the dominant $\beta$ gap also requires on-site and interlayer pairing amplitudes of opposite sign, and thus a sign change of the Cooper-pair wavefunction in real space (section `\hyperref[meth:gaps]{Gap structure of the $s_\pm$ state}'). Only the relative sign of the gaps on different Fermi-surface sheets, to which the pair-breaking response is insensitive, remains to be confirmed by phase-sensitive probes. However, pressures of about $20\,\mathrm{GPa}$ exclude most probes of the bulk, such as inelastic neutron scattering, and Raman scattering in the diamond anvil cell provides a symmetry-resolved spectroscopic reference for the bulk gap that few other probes, if any, can offer.

\section*{Data availability}
Data supporting the findings of this study are available upon reasonable request from the corresponding authors.

\section*{Code availability}
The code used in this study is available upon reasonable request from the corresponding authors.

\printbibliography[segment=1,notcategory=maintext,heading=none]

@article{Zeyher2002,
  title = {{Influence of collective effects and the $d$ charge-density wave on electronic Raman scattering in high-$T_c$ superconductors}},
  author = {Zeyher, R. and Greco, A.},
  journal = {Phys. Rev. Lett.},
  volume = {89},
  issue = {17},
  pages = {177004},
  numpages = {4},
  year = {2002},
  month = {Oct},
  publisher = {American Physical Society},
  doi = {10.1103/PhysRevLett.89.177004},
  url = {https://link.aps.org/doi/10.1103/PhysRevLett.89.177004}
}

@article{Boyd2009,
  title = {{Probing the pairing symmetry of the iron pnictides with electronic Raman scattering}},
  author = {Boyd, G. R. and Devereaux, T. P. and Hirschfeld, P. J. and Mishra, V. and Scalapino, D. J.},
  journal = {Phys. Rev. B},
  volume = {79},
  issue = {17},
  pages = {174521},
  numpages = {8},
  year = {2009},
  month = {May},
  publisher = {American Physical Society},
  doi = {10.1103/PhysRevB.79.174521},
  url = {https://link.aps.org/doi/10.1103/PhysRevB.79.174521}
}

@article{Sun2023,
  author = {Sun, H. and others},
  title = {{Signatures of superconductivity near 80 K in a nickelate under high pressure}},
  journal = {Nature},
  volume = {621},
  pages = {493--498},
  year = {2023},
  doi = {10.1038/s41586-023-06408-7}
}

@article{LiBulk,
  author = {Li, F. and others},
  title = {{Bulk superconductivity up to 96 K in pressurized nickelate single crystals}},
  journal = {Nature},
  volume = {649},
  pages = {871--878},
  year = {2026},
  doi = {10.1038/s41586-025-09954-4}
}

@article{Ko2025,
  author = {Ko, E. K. and others},
  title = {{Signatures of ambient pressure superconductivity in thin film La$_3$Ni$_2$O$_7$}},
  journal = {Nature},
  volume = {638},
  pages = {935--940},
  year = {2025},
  doi = {10.1038/s41586-024-08525-3}
}

@article{Zhou2025,
  author = {Zhou, G. and others},
  title = {{Ambient-pressure superconductivity onset above 40 K in (La,Pr)$_3$Ni$_2$O$_7$ films}},
  journal = {Nature},
  volume = {640},
  pages = {641--646},
  year = {2025},
  doi = {10.1038/s41586-025-08755-z}
}

@article{Shen2026,
  author = {Shen, J. and others},
  title = {{Nodeless superconducting gap and electron-boson coupling in (La,Pr,Sm)$_3$Ni$_2$O$_7$ films}},
  journal = {Science},
  volume = {392},
  pages = {1396--1400},
  year = {2026},
  doi = {10.1126/science.adw8329}
}

@article{SunARPES2026,
  author = {Sun, W. and others},
  title = {{Observation of superconductivity-induced leading-edge gap in a bilayer nickelate}},
  journal = {Nat. Phys.},
  volume = {22},
  pages = {1409--1415},
  year = {2026},
  doi = {10.1038/s41567-026-03396-z}
}

@article{Fan2026,
  author = {Fan, S. and others},
  title = {{Single-particle tunneling spectrum with a robust superconducting gap in La$_2$PrNi$_2$O$_7$ thin films at ambient pressure}},
  journal = {Sci. Adv.},
  volume = {12},
  pages = {eaeg2429},
  year = {2026},
  doi = {10.1126/sciadv.aeg2429}
}

@article{WangSTM2026,
  title = {{Atomically resolved superconducting gap in (La,Pr)$_3$Ni$_2$O$_7$ films}},
  author = {Wang, Xinxin and Chen, Yaqi and Ding, Cui and Xu, Lizhi and Miao, Jian-Jian and Zhou, Guangdi and Chen, Zhuoyu and Sun, Yu-Jie and Jia, Jin-Feng and Xue, Qi-Kun},
  journal = {Phys. Rev. X},
  year = {2026},
  publisher = {American Physical Society},
  doi = {10.1103/rkn7-f5rs},
  url = {https://link.aps.org/doi/10.1103/rkn7-f5rs}
}

@article{Guo2025,
  author = {Guo, J. and others},
  title = {{Revealing superconducting gap in La$_3$Ni$_2$O$_{7-\delta}$ by Andreev reflection spectroscopy under high pressure}},
  journal = {Nat. Commun.},
  volume = {16},
  pages = {10838},
  year = {2025},
  doi = {10.1038/s41467-025-65865-y}
}

@misc{Cao2025,
  author = {Cao, Z.-Y. and others},
  title = {{Direct observation of $d$-wave superconducting gap symmetry in pressurized La$_3$Ni$_2$O$_{7-\delta}$ single crystals}},
  year = {2025},
  eprint = {2509.12606},
  archivePrefix = {arXiv}
}

@article{Devereaux2007,
  author = {Devereaux, T. P. and Hackl, R.},
  title = {{Inelastic light scattering from correlated electrons}},
  journal = {Rev. Mod. Phys.},
  volume = {79},
  pages = {175--233},
  year = {2007},
  doi = {10.1103/RevModPhys.79.175}
}

@article{Bejas2026,
  author = {Bejas, M. and Zhan, J. and Wu, X. and Schnyder, A. P. and Greco, A.},
  title = {{Raman response in superconducting multiorbital systems with application to nickelates}},
  journal = {Phys. Rev. B},
  volume = {113},
  pages = {144504},
  year = {2026},
  doi = {10.1103/mvc9-3dhq}
}

@article{Zhan2026,
  author = {Zhan, J. and others},
  title = {{Detecting pairing symmetry of bilayer nickelates using electronic Raman scattering}},
  journal = {Chin. Phys. Lett.},
  volume = {43},
  pages = {020706},
  year = {2026},
  doi = {10.1088/0256-307X/43/2/020706}
}

@article{Kretzschmar2013,
  author = {Kretzschmar, F. and others},
  title = {{Raman-scattering detection of nearly degenerate $s$-wave and $d$-wave pairing channels in iron-based Ba$_{0.6}$K$_{0.4}$Fe$_2$As$_2$ and Rb$_{0.8}$Fe$_{1.6}$Se$_2$ superconductors}},
  journal = {Phys. Rev. Lett.},
  volume = {110},
  pages = {187002},
  year = {2013},
  doi = {10.1103/PhysRevLett.110.187002}
}

@article{Boehm2014,
  author = {B{\"o}hm, T. and others},
  title = {{Balancing act: Evidence for a strong subdominant $d$-wave pairing channel in Ba$_{0.6}$K$_{0.4}$Fe$_2$As$_2$}},
  journal = {Phys. Rev. X},
  volume = {4},
  pages = {041046},
  year = {2014},
  doi = {10.1103/PhysRevX.4.041046}
}

@article{sauer10,
  title = {{Screening of the Raman response in multiband superconductors: Application to iron pnictides}},
  author = {Sauer, C. and Blumberg, G.},
  journal = {Phys. Rev. B},
  volume = {82},
  issue = {1},
  pages = {014525},
  numpages = {10},
  year = {2010},
  month = {Jul},
  publisher = {American Physical Society},
  doi = {10.1103/PhysRevB.82.014525},
  url = {https://link.aps.org/doi/10.1103/PhysRevB.82.014525}
}

@article{Luo2023,
  author = {Luo, Z. and others},
  title = {{Bilayer two-orbital model of La$_3$Ni$_2$O$_7$ under pressure}},
  journal = {Phys. Rev. Lett.},
  volume = {131},
  pages = {126001},
  year = {2023},
  doi = {10.1103/PhysRevLett.131.126001}
}

@article{Yang2023,
  author = {Yang, Q.-G. and others},
  title = {{Possible $s_{\pm}$-wave superconductivity in La$_3$Ni$_2$O$_7$}},
  journal = {Phys. Rev. B},
  volume = {108},
  pages = {L140505},
  year = {2023},
  doi = {10.1103/PhysRevB.108.L140505}
}

@article{Sakakibara2024,
  author = {Sakakibara, H. and others},
  title = {{Possible high-$T_c$ superconductivity in La$_3$Ni$_2$O$_7$ under high pressure through manifestation of a nearly half-filled bilayer Hubbard model}},
  journal = {Phys. Rev. Lett.},
  volume = {132},
  pages = {106002},
  year = {2024},
  doi = {10.1103/PhysRevLett.132.106002}
}

@article{Zhan2025,
  author = {Zhan, J. and others},
  title = {{Cooperation between electron-phonon coupling and electronic interaction in bilayer nickelates La$_3$Ni$_2$O$_7$}},
  journal = {Phys. Rev. Lett.},
  volume = {134},
  pages = {136002},
  year = {2025},
  doi = {10.1103/PhysRevLett.134.136002}
}

@article{Zhan2026npj,
  author = {Zhan, J. and Le, C. and Wu, X. and Hu, J.},
  title = {{Impact of nonlocal Coulomb repulsion on superconductivity and density-wave orders in bilayer nickelates}},
  journal = {npj Quantum Mater.},
  volume = {11},
  pages = {70},
  year = {2026},
  doi = {10.1038/s41535-026-00883-7}
}

@article{Lu2024,
  author = {Lu, C. and others},
  title = {{Interlayer-coupling-driven high-temperature superconductivity in La$_3$Ni$_2$O$_7$ under pressure}},
  journal = {Phys. Rev. Lett.},
  volume = {132},
  pages = {146002},
  year = {2024},
  doi = {10.1103/PhysRevLett.132.146002}
}

@article{Jiang2024,
  author = {Jiang, K. and others},
  title = {{High-temperature superconductivity in La$_3$Ni$_2$O$_7$}},
  journal = {Chin. Phys. Lett.},
  volume = {41},
  pages = {017402},
  year = {2024},
  doi = {10.1088/0256-307X/41/1/017402}
}

@article{Fan2024,
  author = {Fan, Z. and others},
  title = {{Superconductivity in nickelate and cuprate superconductors with strong bilayer coupling}},
  journal = {Phys. Rev. B},
  volume = {110},
  pages = {024514},
  year = {2024},
  doi = {10.1103/PhysRevB.110.024514}
}

@article{Damascelli2003,
  author = {Damascelli, A. and Hussain, Z. and Shen, Z.-X.},
  title = {{Angle-resolved photoemission studies of the cuprate superconductors}},
  journal = {Rev. Mod. Phys.},
  volume = {75},
  pages = {473--541},
  year = {2003},
  doi = {10.1103/RevModPhys.75.473}
}

@article{Hou2023,
  author = {Hou, J. and others},
  title = {{Emergence of high-temperature superconducting phase in pressurized La$_3$Ni$_2$O$_7$ crystals}},
  journal = {Chin. Phys. Lett.},
  volume = {40},
  pages = {117302},
  year = {2023},
  doi = {10.1088/0256-307X/40/11/117302}
}

@article{ZhangY2024,
  author = {Zhang, Y. and others},
  title = {{High-temperature superconductivity with zero resistance and strange-metal behaviour in La$_3$Ni$_2$O$_{7-\delta}$}},
  journal = {Nat. Phys.},
  volume = {20},
  pages = {1269--1273},
  year = {2024},
  doi = {10.1038/s41567-024-02515-y}
}

@article{ZhouY2025,
  author = {Zhou, Y. and others},
  title = {{Investigations of key issues on the reproducibility of high-$T_c$ superconductivity emerging from compressed La$_3$Ni$_2$O$_7$}},
  journal = {Matter Radiat. Extremes},
  volume = {10},
  pages = {027801},
  year = {2025},
  doi = {10.1063/5.0247684}
}

@article{WangN2024,
  author = {Wang, N. and others},
  title = {{Bulk high-temperature superconductivity in pressurized tetragonal La$_2$PrNi$_2$O$_7$}},
  journal = {Nature},
  volume = {634},
  pages = {579--584},
  year = {2024},
  doi = {10.1038/s41586-024-07996-8}
}

@article{Goncharov2003,
  author = {Goncharov, A. F. and Struzhkin, V. V.},
  title = {{Raman spectroscopy of metals, high-temperature superconductors and related materials under high pressure}},
  journal = {J. Raman Spectrosc.},
  volume = {34},
  pages = {532--548},
  year = {2003},
  doi = {10.1002/jrs.1030}
}

@article{Auvray2021,
  author = {Auvray, N. and others},
  title = {{Exploration of Hg-based cuprate superconductors by Raman spectroscopy under hydrostatic pressure}},
  journal = {Phys. Rev. B},
  volume = {103},
  pages = {195130},
  year = {2021},
  doi = {10.1103/PhysRevB.103.195130}
}

@misc{Gim2026,
  author = {Gim, D.-H. and others},
  title = {{Spectroscopic evidence of competing diagonal spin interactions and spin disproportionation in the bilayer nickelate La$_3$Ni$_2$O$_7$}},
  year = {2026},
  eprint = {2602.05365},
  archivePrefix = {arXiv}
}

@article{Inosov2011,
  author = {Inosov, D. S. and others},
  title = {{Crossover from weak to strong pairing in unconventional superconductors}},
  journal = {Phys. Rev. B},
  volume = {83},
  pages = {214520},
  year = {2011},
  doi = {10.1103/PhysRevB.83.214520}
}

@article{Einzel1996,
  author = {Einzel, D. and Hackl, R.},
  title = {{Electronic Raman scattering in copper oxide superconductors}},
  journal = {J. Raman Spectrosc.},
  volume = {27},
  number = {3-4},
  pages = {307--319},
  year = {1996},
  doi = {10.1002/(SICI)1097-4555(199603)27:3/4<307::AID-JRS966>3.0.CO;2-J}
}

@article{Mandyam2026,
  author = {Mandyam, S. V. and others},
  title = {{Uncovering origins of heterogeneous superconductivity in La$_3$Ni$_2$O$_7$}},
  journal = {Nature},
  volume = {651},
  pages = {54--60},
  year = {2026},
  doi = {10.1038/s41586-025-10095-x}
}

@misc{Puphal2026,
  author = {Puphal, P. and others},
  title = {{Separating the density wave phase from zero-resistance superconductivity in La$_4$Ni$_3$O$_{10}$}},
  year = {2026},
  eprint = {2610.38959},
  archivePrefix = {arXiv}
}

@article{Li2026,
  title = {{Three-Dimensional Electronic Structures in Superconducting Ruddlesden-Popper Bilayer Nickelate Films}},
  author = {Li, Yueying and Xu, Lizhi and Lv, Wei and Nie, Zihao and Wang, Zechao and Miao, Yu and Shen, Jianchang and Zhou, Guangdi and Song, Wenhua and Wang, Heng and Huang, Haoliang and He, Junfeng and Jia, Jin-Feng and Li, Peng and Xue, Qi-Kun and Chen, Zhuoyu},
  journal = {Phys. Rev. X},
  volume = {16},
  issue = {3},
  pages = {031016},
  numpages = {7},
  year = {2026},
  month = {Jul},
  publisher = {American Physical Society},
  doi = {10.1103/466c-8sl4},
  url = {https://link.aps.org/doi/10.1103/466c-8sl4}
}

@misc{Miao2026,
  author = {Miao, Y. and others},
  title = {{Thermodynamic phase transition, pairing symmetry and Fermi surface topology in Ruddlesden-Popper nickelate films}},
  year = {2026},
  eprint = {2608.03908},
  archivePrefix = {arXiv}
}

@misc{Liang2026STM,
  author = {Liang, Zhen and Wei, Tianheng and Ren, Wei and Ji, Haoran and Xie, Zheyuan and Liu, Yanzhao and Wang, Ziqiang and Wang, Jian},
  title = {{Observation of flat-bottom U-shaped energy gap in high-$T_c$ nickelate (La,Pr)$_3$Ni$_2$O$_7$ thin films}},
  year = {2026},
  eprint = {2605.15703},
  archivePrefix = {arXiv},
  primaryClass = {cond-mat.supr-con}
}

@misc{Huang2026,
  author = {Huang, J. and Ramakrishnan, Sitaram and Rodi\`ere, P. and Toulemonde, P. and Rahmany, Z. and Bal\'edent, V. and Vignolle, B. and Marik, Sourav and Fertey, P. and Foury-Leylekian, P.},
  title = {{Pressure-Driven Structural Transitions without a Displacive Charge-Density Wave in La$_2$SmNi$_2$O$_7$}},
  year = {2026},
  eprint = {2607.03363},
  archivePrefix = {arXiv}
}

@article{Gu2025,
  author = {Gu, Y. and others},
  title = {{Effective model and pairing tendency in the bilayer Ni-based superconductor La$_3$Ni$_2$O$_7$}},
  journal = {Phys. Rev. B},
  volume = {111},
  pages = {174506},
  year = {2025},
  doi = {10.1103/PhysRevB.111.174506}
}

@article{YangYF2023,
  author = {Yang, Y.-F. and others},
  title = {{Interlayer valence bonds and two-component theory for high-$T_c$ superconductivity of La$_3$Ni$_2$O$_7$ under pressure}},
  journal = {Phys. Rev. B},
  volume = {108},
  pages = {L201108},
  year = {2023},
  doi = {10.1103/PhysRevB.108.L201108}
}

@article{LiuYB2023,
  author = {Liu, Y.-B. and others},
  title = {{$s_{\pm}$-wave pairing and the destructive role of apical-oxygen deficiencies in La$_3$Ni$_2$O$_7$ under pressure}},
  journal = {Phys. Rev. Lett.},
  volume = {131},
  pages = {236002},
  year = {2023},
  doi = {10.1103/PhysRevLett.131.236002}
}

@article{ZhangY2024NC,
  author = {Zhang, Y. and others},
  title = {{Structural phase transition, $s_{\pm}$-wave pairing, and magnetic stripe order in bilayered superconductor La$_3$Ni$_2$O$_7$ under pressure}},
  journal = {Nat. Commun.},
  volume = {15},
  pages = {2470},
  year = {2024},
  doi = {10.1038/s41467-024-46622-z}
}

@article{Khaliullin2026,
  author = {Khaliullin, G. and Chaloupka, J.},
  title = {{Orbital order and superconductivity in bilayer nickelate compounds}},
  journal = {Phys. Rev. B},
  volume = {113},
  pages = {L041115},
  year = {2026},
  doi = {10.1103/4qsd-ws9c}
}

@article{Ouyang2024,
  author = {Ouyang, Z. and others},
  title = {{Absence of electron-phonon coupling superconductivity in the bilayer phase of La$_3$Ni$_2$O$_7$ under pressure}},
  journal = {npj Quantum Mater.},
  volume = {9},
  pages = {80},
  year = {2024},
  doi = {10.1038/s41535-024-00689-5}
}

@article{Lechermann2023,
  author = {Lechermann, F. and others},
  title = {{Electronic correlations and superconducting instability in La$_3$Ni$_2$O$_7$ under high pressure}},
  journal = {Phys. Rev. B},
  volume = {108},
  pages = {L201121},
  year = {2023},
  doi = {10.1103/PhysRevB.108.L201121}
}

@misc{LiuYB2026,
  author = {Liu, Y.-B. and others},
  title = {{Orbital-selective diagonal-gap test of pairing in La$_3$Ni$_2$O$_7$}},
  year = {2026},
  eprint = {2606.29470v3},
  archivePrefix = {arXiv}
}

@misc{LiuH2026,
  author = {Liu, H. and Khaliullin, G.},
  title = {{Triplon-mediated pairing and the superconducting gap structure in bilayer nickelates}},
  year = {2026},
  eprint = {2602.23989},
  archivePrefix = {arXiv}
}

@misc{Scholten2026,
  author = {Scholten, M. and others},
  title = {{Nodal orbital-anti-phase superconducting state in bilayer nickelates}},
  year = {2026},
  eprint = {2609.29263},
  archivePrefix = {arXiv}
}

@article{Beloborodov2007,
  author = {Beloborodov, I. S. and others},
  title = {{Granular electronic systems}},
  journal = {Rev. Mod. Phys.},
  volume = {79},
  pages = {469--518},
  year = {2007},
  doi = {10.1103/RevModPhys.79.469}
}

@article{Sacepe2020,
  author = {Sac{\'e}p{\'e}, B. and Feigel'man, M. and Klapwijk, T. M.},
  title = {{Quantum breakdown of superconductivity in low-dimensional materials}},
  journal = {Nat. Phys.},
  volume = {16},
  pages = {734--746},
  year = {2020},
  doi = {10.1038/s41567-020-0905-x}
}

@article{Emery1995,
  author = {Emery, V. J. and Kivelson, S. A.},
  title = {{Importance of phase fluctuations in superconductors with small superfluid density}},
  journal = {Nature},
  volume = {374},
  pages = {434--437},
  year = {1995},
  doi = {10.1038/374434a0}
}

@article{Pan2001,
  author = {Pan, S. H. and others},
  title = {{Microscopic electronic inhomogeneity in the high-$T_c$ superconductor Bi$_2$Sr$_2$CaCu$_2$O$_{8+x}$}},
  journal = {Nature},
  volume = {413},
  pages = {282--285},
  year = {2001},
  doi = {10.1038/35095012}
}

@misc{ZhangZ2026,
  author = {Zhang, Z. and others},
  title = {{Mimicry of $d$-wave Andreev signatures by interlayer pairing}},
  year = {2026},
  eprint = {2611.10130},
  archivePrefix = {arXiv}
}

@article{Kretzschmar2016,
  author = {Kretzschmar, F. and others},
  title = {{Critical spin fluctuations and the origin of nematic order in Ba(Fe$_{1-x}$Co$_x$)$_2$As$_2$}},
  journal = {Nat. Phys.},
  volume = {12},
  pages = {560--563},
  year = {2016},
  doi = {10.1038/nphys3634}
}

@article{Liu2025NatMater,
  author = {Liu, Y. and others},
  title = {{Superconductivity and normal-state transport in compressively strained La$_2$PrNi$_2$O$_7$ thin films}},
  journal = {Nat. Mater.},
  volume = {24},
  pages = {1221--1227},
  year = {2025},
  doi = {10.1038/s41563-025-02258-y}
}

@article{Liu2024NatCommun,
  author = {Liu, Z. and others},
  title = {{Electronic correlations and partial gap in the bilayer nickelate La$_3$Ni$_2$O$_7$}},
  journal = {Nat. Commun.},
  volume = {15},
  pages = {7570},
  year = {2024},
  doi = {10.1038/s41467-024-52001-5}
}

@article{Zhou2026NSR,
  author = {Zhou, G. and others},
  title = {{Superconductivity onset above 60 K in ambient-pressure nickelate films}},
  journal = {Natl Sci. Rev.},
  volume = {13},
  pages = {nwag151},
  year = {2026},
  doi = {10.1093/nsr/nwag151}
}

@article{Baroni2001,
  author = {Baroni, S. and de Gironcoli, S. and Dal Corso, A. and Giannozzi, P.},
  title = {{Phonons and related crystal properties from density-functional perturbation theory}},
  journal = {Rev. Mod. Phys.},
  volume = {73},
  pages = {515--562},
  year = {2001},
  doi = {10.1103/RevModPhys.73.515}
}

@article{Giannozzi2009,
  author = {Giannozzi, P. and others},
  title = {{QUANTUM ESPRESSO: a modular and open-source software project for quantum simulations of materials}},
  journal = {J. Phys. Condens. Matter},
  volume = {21},
  pages = {395502},
  year = {2009},
  doi = {10.1088/0953-8984/21/39/395502}
}

@article{Giannozzi2017,
  author = {Giannozzi, P. and others},
  title = {{Advanced capabilities for materials modelling with Quantum ESPRESSO}},
  journal = {J. Phys. Condens. Matter},
  volume = {29},
  pages = {465901},
  year = {2017},
  doi = {10.1088/1361-648X/aa8f79}
}

@article{Perdew1996,
  author = {Perdew, J. P. and Burke, K. and Ernzerhof, M.},
  title = {{Generalized gradient approximation made simple}},
  journal = {Phys. Rev. Lett.},
  volume = {77},
  pages = {3865--3868},
  year = {1996},
  doi = {10.1103/PhysRevLett.77.3865}
}

@article{Jiang2025PRL,
  author = {Jiang, K.-Y. and Cao, Y.-H. and Yang, Q.-G. and Lu, H.-Y. and Wang, Q.-H.},
  title = {{Theory of pressure dependence of superconductivity in bilayer nickelate La$_3$Ni$_2$O$_7$}},
  journal = {Phys. Rev. Lett.},
  volume = {134},
  pages = {076001},
  year = {2025},
  doi = {10.1103/PhysRevLett.134.076001}
}

@article{Blumberg2002,
  author = {Blumberg, G. and others},
  title = {{Nonmonotonic $d_{x^2-y^2}$ superconducting order parameter in Nd$_{2-x}$Ce$_x$CuO$_4$}},
  journal = {Phys. Rev. Lett.},
  volume = {88},
  pages = {107002},
  year = {2002},
  doi = {10.1103/PhysRevLett.88.107002}
}

@article{Zeyher1990,
  author = {Zeyher, R. and Zwicknagl, G.},
  title = {{Superconductivity-induced phonon self-energy effects in high-$T_c$ superconductors}},
  journal = {Z. Phys. B},
  volume = {78},
  pages = {175--190},
  year = {1990},
  doi = {10.1007/BF01307833}
}

@article{Devereaux1996,
  author  = {Devereaux, T. P. and Virosztek, A. and Zawadowski, A.},
  title   = {{Multiband electronic Raman scattering in bilayer superconductors}},
  journal = {Phys. Rev. B},
  volume  = {54},
  pages   = {12523},
  year    = {1996},
  doi     = {10.1103/PhysRevB.54.12523}
}

@article{Venturini2000,
  author  = {Venturini, F. and Michelucci, U. and Devereaux, T. P. and Kampf, A. P.},
  title   = {{Collective spin fluctuation mode and Raman scattering in superconducting cuprates}},
  journal = {Phys. Rev. B},
  volume  = {62},
  pages   = {15204},
  year    = {2000},
  doi     = {10.1103/PhysRevB.62.15204}
}

@article{Puviani2021,
  author  = {Puviani, M. and Baum, A. and Ono, S. and Ando, Y. and Hackl, R. and Manske, D.},
  title   = {{Calculation of an enhanced $A_{1g}$ symmetry mode induced by Higgs oscillations in the Raman spectrum of high-temperature cuprate superconductors}},
  journal = {Phys. Rev. Lett.},
  volume  = {127},
  pages   = {197001},
  year    = {2021},
  doi     = {10.1103/PhysRevLett.127.197001}
}

@misc{ZhangH2026,
  author = {Zhang, H. and others},
  title = {{Competing magnetism and weakly anisotropic superconductivity in pressurized single-crystal La$_3$Ni$_2$O$_7$}},
  year = {2026},
  eprint = {2611.39741},
  archivePrefix = {arXiv}
}

@misc{ZhangH2025v1,
  author = {Zhang, H. and others},
  title = {{Identifying the structure of La$_3$Ni$_2$O$_7$ in the pressurized superconducting state}},
  year = {2025},
  eprint = {2511.15265v1},
  archivePrefix = {arXiv}
}

@article{Michon2026,
  author = {Michon, B. and Yu, Y. and D'Al{\`o}, B. and Stellino, E. and N{\'e}meth, G. and Wang, B. and Sun, J. and Cheng, J. and Postorino, P. and Borondics, F. and Capitani, F.},
  title = {{Metallic crossover through the tilt-free transition in La$_3$Ni$_2$O$_7$ at high pressure and temperature}},
  journal = {Phys. Rev. B},
  volume = {114},
  pages = {L140102},
  year = {2026},
  doi = {10.1103/832c-p7qj}
}

@article{Puphal2026NRP,
  author = {Puphal, P. and Sch{\"a}fer, T. and Keimer, B. and Hepting, M.},
  title = {{Superconductivity in infinite-layer and Ruddlesden--Popper nickelates}},
  journal = {Nat. Rev. Phys.},
  volume = {8},
  pages = {70--85},
  year = {2026},
  doi = {10.1038/s42254-025-00898-2}
}

@article{WangZ2026,
  author = {Wang, Z. and Wang, Y. and Jiang, K. and Hu, J. and Zhang, F.-C.},
  title = {{Discriminating gap symmetries of superconducting La$_3$Ni$_2$O$_7$}},
  journal = {Sci. Bull.},
  year = {2026},
  doi = {10.1016/j.scib.2026.10.051}
}

@article{Maier2026npj,
  author = {Maier, T. A. and Doak, P. and Lin, L.-F. and Zhang, Y. and Moreo, A. and Dagotto, E.},
  title = {{Interlayer pairing in bilayer nickelates}},
  journal = {npj Quantum Mater.},
  volume = {11},
  pages = {19},
  year = {2026},
  doi = {10.1038/s41535-026-00849-9}
}

@article{Qu2024,
  author = {Qu, X.-Z. and Qu, D.-W. and Chen, J. and Wu, C. and Yang, F. and Li, W. and Su, G.},
  title = {{Bilayer $t$-$J$-$J_\perp$ model and magnetically mediated pairing in the pressurized nickelate La$_3$Ni$_2$O$_7$}},
  journal = {Phys. Rev. Lett.},
  volume = {132},
  pages = {036502},
  year = {2024},
  doi = {10.1103/PhysRevLett.132.036502}
}

@article{Dong2024,
  author = {Dong, Z. and Huo, M. and Li, J. and Li, J. and Li, P. and Sun, H. and Gu, L. and Lu, Y. and Wang, M. and Wang, Y. and Chen, Z.},
  title = {{Visualization of oxygen vacancies and self-doped ligand holes in La$_3$Ni$_2$O$_{7-\delta}$}},
  journal = {Nature},
  volume = {630},
  pages = {847--852},
  year = {2024},
  doi = {10.1038/s41586-024-07482-1}
}

@article{ChenX2025,
  author = {Chen, X. and Poldi, E. H. T. and Huyan, S. and Chapai, R. and Zheng, H. and Bud'ko, S. L. and Welp, U. and Canfield, P. C. and Hemley, R. J. and Mitchell, J. F. and Phelan, D.},
  title = {{Low fractional volume superconductivity in single crystals of Pr$_4$Ni$_3$O$_{10}$ under pressure}},
  journal = {Phys. Rev. B},
  volume = {111},
  pages = {094525},
  year = {2025},
  doi = {10.1103/PhysRevB.111.094525}
}

@article{He2026,
  author = {He, G. and Shen, J. and Xie, S. and Zhang, H. and Huo, M. and Shu, J. and Hu, D. and Zhou, X. and Zhang, Y. and Qin, L. and Qiao, L. and Liu, H. and Hu, C. and Dong, X. and Wang, D. and Liu, J. and Hu, W. and Yuan, J. and Yan, Y. and Qi, Z. and Jin, K. and Du, Z. and Wang, M. and Feng, D.-L.},
  title = {{Anisotropic electronic correlations in the spin density wave state of La$_3$Ni$_2$O$_7$}},
  journal = {Nat. Commun.},
  volume = {17},
  pages = {6272},
  year = {2026},
  doi = {10.1038/s41467-026-72810-0}
}

@article{ZhangY2023L,
  author = {Zhang, Y. and Lin, L.-F. and Moreo, A. and Dagotto, E.},
  title = {{Electronic structure, dimer physics, orbital-selective behavior, and magnetic tendencies in the bilayer nickelate superconductor La$_3$Ni$_2$O$_7$ under pressure}},
  journal = {Phys. Rev. B},
  volume = {108},
  pages = {L180510},
  year = {2023},
  doi = {10.1103/PhysRevB.108.L180510}
}

@misc{LaBollita2023,
  author = {LaBollita, H. and Pardo, V. and Norman, M. R. and Botana, A. S.},
  title = {{Electronic structure and magnetic properties of La$_3$Ni$_2$O$_7$ under pressure: active role of the Ni-$d_{x^2-y^2}$ orbitals}},
  year = {2023},
  eprint = {2309.17279},
  archivePrefix = {arXiv}
}

@article{Xu2023,
  author = {Xu, K.-J. and others},
  title = {{Bogoliubov quasiparticle on the gossamer Fermi surface in electron-doped cuprates}},
  journal = {Nat. Phys.},
  volume = {19},
  pages = {1834--1840},
  year = {2023},
  doi = {10.1038/s41567-023-02209-x}
}

@article{LeTacon2006,
  author = {Le Tacon, M. and others},
  title = {{Two energy scales and two distinct quasiparticle dynamics in the superconducting state of underdoped cuprates}},
  journal = {Nat. Phys.},
  volume = {2},
  pages = {537--543},
  year = {2006},
  doi = {10.1038/nphys362}
}

@misc{WangZ2026growth,
  author = {Wang, Z. and others},
  title = {{Electron-like high-temperature superconductivity induced by compressive strain in La$_2$PrNi$_2$O$_7$ thin films}},
  year = {2026},
  eprint = {2608.01295},
  archivePrefix = {arXiv}
}

@misc{Duan2025,
  author = {Duan, G. and others},
  title = {{Orbital-selective correlation effects and superconducting pairing symmetry in a multiorbital $t$-$J$ model for bilayer nickelates}},
  year = {2025},
  eprint = {2502.09195},
  archivePrefix = {arXiv}
}

@article{XuM2026,
  author = {Xu, M. and others},
  title = {{Pressure-induced phase transitions in bilayer La$_3$Ni$_2$O$_7$}},
  journal = {J. Phys. Chem. C},
  volume = {130},
  pages = {4911--4918},
  year = {2026},
  doi = {10.1021/acs.jpcc.5c07252}
}

@misc{SupplInfo,
  howpublished = {Supplementary Information containing Supplementary Figs.~1--3, URL to be inserted by the publisher},
  year = {2026}
}

\section*{Acknowledgements}
The authors thank G.~Khaliullin and W.~Metzner for fruitful discussions. The use of facilities and high-pressure equipment of the Quantum Materials Department of H.~Takagi at MPI-FKF is gratefully acknowledged. The authors also thank M.~Minola for continued support, including access to the Raman spectrometers. 
Part of the results presented in this work were obtained by using the facilities of
the CCT-Rosario Computational Center, member of the High Performance Computing National System (SNCAD, MincyT-Argentina). A.~Greco acknowledges the MPI-FKF for hospitality and financial support. 

\section*{Author contributions}
M.H., A.G., and B.K. conceived the project. A.S. and V.S. performed the Raman measurements, and A.S. analysed the data, under the supervision of M.H. Raman response calculations were performed by M.B. and A.G., and the model was developed by M.B., A.P.S., X.W., and A.G. The diamond anvil cells were prepared and loaded by A.S. under the supervision of P.R. The crystals were grown and characterized by J.Y. and F.L. under the supervision of J.Z. Phonon calculations were performed by C.L., and X.W. supervised the analysis. M.H. and A.G. wrote the manuscript, with input from all authors.

\section*{Funding}
J.Z. was supported by the Natural Science Foundation of Shandong Province, China (Grant No. ZR2026ZD32), and the National Natural Science Foundation of China (Grants Nos. 12374457 and 12074219).
X.W. is supported by the National Key R\&D Program of China (Grant No. 2023YFA1407300) and the National Natural Science Foundation of China (Grants No. 12574151, No. 12447103, and No. 12447101).

\section*{Competing interests}
The authors declare no competing interests.

\clearpage
\onecolumn
\section*{Extended Data}
\setcounter{figure}{0}
\setcounter{table}{0}
\renewcommand{\figurename}{Extended Data Fig.}
\renewcommand{\tablename}{Extended Data Table}
\captionsetup[table]{position=top}

\begin{figure}[h!]
    \centering
    \includegraphics[width=0.99\linewidth,height=1\textheight,keepaspectratio]{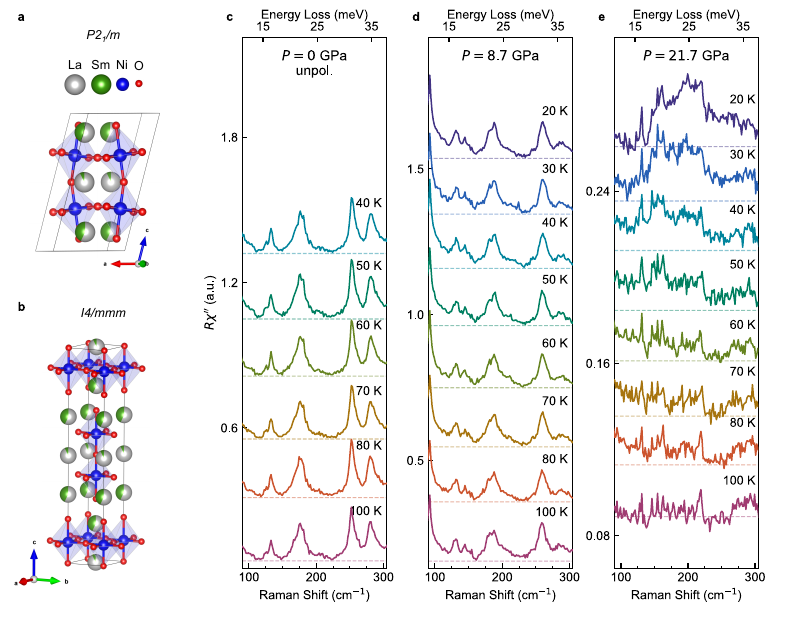}
    \caption{\textbf{Crystal structures and temperature-dependent Raman spectra at different pressures.} \textbf{a}, \textbf{b}, Crystal structure of La$_2$SmNi$_2$O$_7$ in the monoclinic space group $P2_1/m$ at ambient pressure (\textbf{a}) and in the tetragonal space group $I4/mmm$ at high pressure (\textbf{b}). Solid black lines indicate the unit cells. \textbf{c}-\textbf{e}, Unpolarized Raman spectra of crystal~4 at $0\,\mathrm{GPa}$ (\textbf{c}), crystal~2 at $8.7\,\mathrm{GPa}$ (\textbf{d}) and crystal~1 at $21.7\,\mathrm{GPa}$ (\textbf{e}), measured between $40$ and $100\,\mathrm{K}$ (\textbf{c}) and between $20$ and $100\,\mathrm{K}$ (\textbf{d}, \textbf{e}). The difference spectra in Figs.~\ref{fig:1}d-f are obtained from these spectra. The spectra are offset vertically for clarity, and dashed lines are horizontal guides to the eye below each spectrum.}
\label{fig:raw_temperature_series}
    \label{fig:raw}
\end{figure}

\begin{figure}[h!]
    \centering
    \includegraphics[width=1\linewidth]{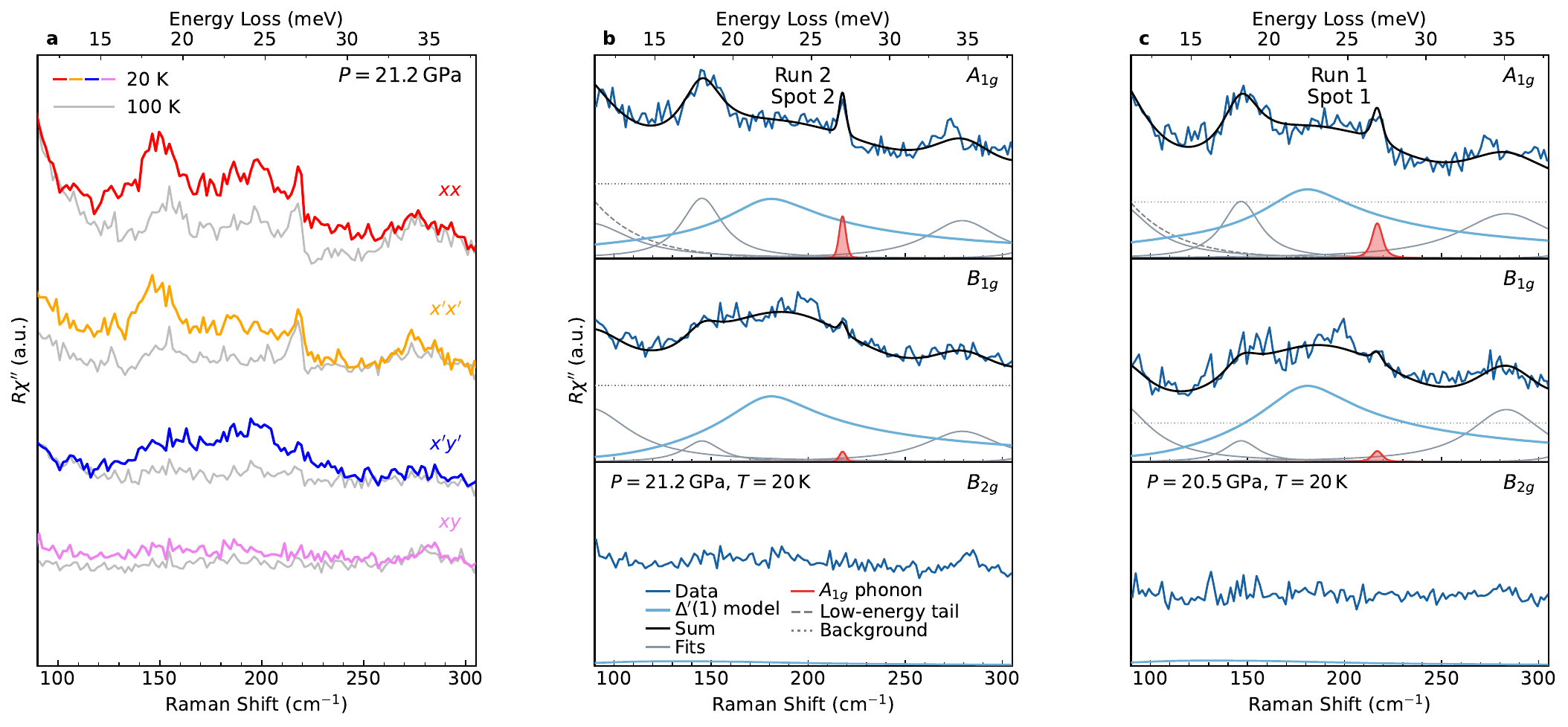}
    \caption{\textbf{Polarized Raman spectra measured in four polarization configurations, spectral decomposition and validity of the selection rules.} \textbf{a}, Raman spectra of crystal~2 at $21.2\,\mathrm{GPa}$ measured in the $xx$, $x'x'$, $x'y'$ and $xy$ configurations at $20\,\mathrm{K}$ (coloured curves) and $100\,\mathrm{K}$ (grey curves). Here $x$ and $y$ are parallel to the Ni-O bonds, and $x'$ and $y'$ are rotated by $45^\circ$. The symmetry channels in \textbf{b} and in Fig.~\ref{fig:2} are obtained from these spectra (section `\hyperref[meth:raman]{Raman measurements}'). The pairs of spectra are offset vertically for clarity. \textbf{b}, \textbf{c}, Spectra in the $A_{1g}$, $B_{1g}$ and $B_{2g}$ channels at $20\,\mathrm{K}$, measured in two runs on crystal~2 at $21.2\,\mathrm{GPa}$ (run~2, spot 2, \textbf{b}) and $20.5\,\mathrm{GPa}$ (run~1, spot 1, \textbf{c}). The fits decompose the spectra into the components indicated in the legend (section `\hyperref[ed:fits]{Analysis of spectra}'). The pair-breaking peak near $190\,\mathrm{cm}^{-1}$ is described by the calculated response of the $s_{\pm}$ state for $\Delta'(1)$, as in Fig.~\ref{fig:2}h-j. Grey Voigt profiles describe the feature near $150\,\mathrm{cm}^{-1}$, and the remaining grey profiles capture background features. The red shaded profile is the phonon near $218\,\mathrm{cm}^{-1}$, assigned to the $A_{1g}$ mode of the $I4/mmm$ structure (section `\hyperref[meth:phonons]{Phonon calculations}'). The $B_{2g}$ spectra without notable features are shown without fits. The strong $A_{1g}$ phonon in the $A_{1g}$ channel and its much weaker intensity in the $B_{1g}$ channel show that the selection rules are well preserved at high pressure in the diamond anvil cell.}
    \label{fig:four_polarization_channels}
    \label{fig:fourchannels}
\end{figure}

\begin{table}[h!]
\caption{\textbf{Calculated phonon frequencies of the high-pressure structure.} $\Gamma$-point frequencies of La$_3$Ni$_2$O$_7$ in the tetragonal $I4/mmm$ structure at $20\,\mathrm{GPa}$ (section `\hyperref[meth:phonons]{Phonon calculations}'). The $A_{1g}$, $B_{1g}$, and $E_g$ modes are Raman active, the $A_{2u}$ and $E_u$ optical modes are infrared active, and the $B_{2u}$ mode is silent. $E$ modes are doubly degenerate. The three acoustic modes ($A_{2u}+E_u$) at zero frequency are not listed.}
\label{A.5}
\begin{tabular}{|P{4cm}|P{4cm}|}
\hline
\textbf{Mode symmetry} & \textbf{Frequency ($\mathrm{cm}^{-1}$)} \\
\hline
$E_u$ & 90.9 \\
$E_g$ & 91.8 \\
$E_u$ & 162.4 \\
$E_g$ & 183.5 \\
$A_{2u}$ & 185.1 \\
$A_{2u}$ & 189.3 \\
$A_{1g}$ & 207.7 \\
$E_u$ & 217.4 \\
$A_{1g}$ & 252.0 \\
$B_{2u}$ & 258.6 \\
$E_g$ & 269.3 \\
$E_u$ & 287.0 \\
$B_{1g}$ & 287.9 \\
$A_{2u}$ & 330.6 \\
$E_u$ & 348.4 \\
$E_g$ & 355.0 \\
$A_{1g}$ & 430.9 \\
$A_{2u}$ & 468.2 \\
$A_{1g}$ & 484.9 \\
$A_{2u}$ & 590.3 \\
$E_g$ & 742.8 \\
$E_u$ & 747.0 \\
\hline
\end{tabular}
\end{table}

\begin{figure}[h!]
    \centering
    \includegraphics[width=0.94\linewidth]{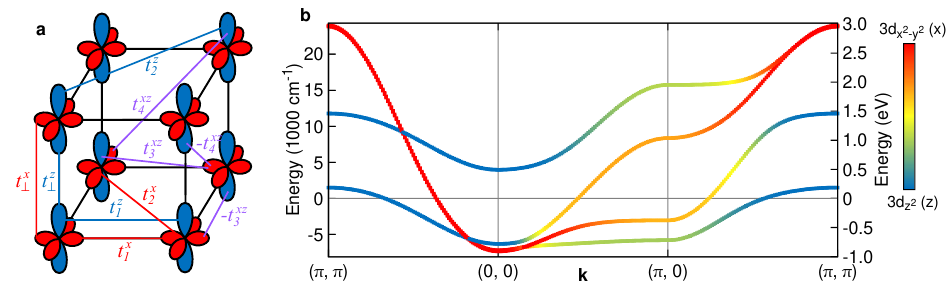}
    \caption{\textbf{Hopping terms and band structure of the bilayer two-orbital model.} \textbf{a}, Sketch of the $3d_{x^2-y^2}$ (red) and $3d_{z^2}$ (blue) orbitals in the bilayer. Coloured lines indicate the hopping terms of the model, labelled as in Extended Data Table~\ref{tab:hoppings}. \textbf{b}, Energy bands $e_1({\bf k})$ to $e_4({\bf k})$ relative to the Fermi level along the path $(\pi,\pi)$-$(0,0)$-$(\pi,0)$-$(\pi,\pi)$ of the two-dimensional Brillouin zone. The colour scale gives the Ni orbital character, from $3d_{x^2-y^2}$ to $3d_{z^2}$.}
    \label{fig:hoppings}
\end{figure}

\begin{table}[h]
  \centering
  \caption{\textbf{Tight-binding parameters.} Hoppings and on-site energies (in eV) used in the bilayer two-orbital model.}
  \label{tab:hoppings}
  \begin{tabular}{ccccc}
    \hline
    $t^x_1$ & $t^z_1$ & $t^x_2$ & $t^z_2$ & $t^{xz}_3$ \\
    \hline
    $-0.483$ & $-0.121$ & $0.071$ & $-0.018$ & $0.242$\\
    \hline
    $t^{xz}_4$ & $t^x_{\perp}$ & $t^z_{\perp}$ & $\epsilon^x$ & $\epsilon^z$ \\
    \hline
    $-0.037$ & $0.009$ & $-0.637$ & $0.747$ & $0.411$ \\
    \hline
  \end{tabular}
\end{table}

\begin{figure}[h!]
    \centering
    \includegraphics[width=0.94\linewidth]{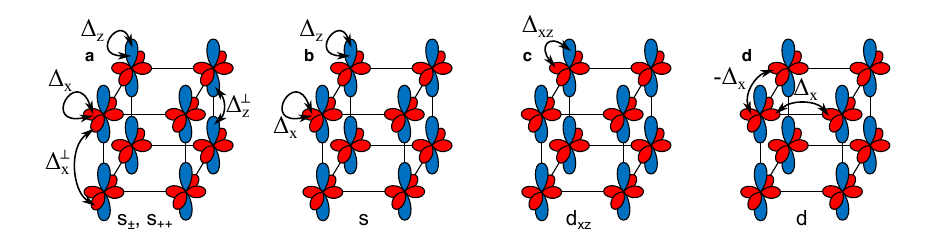}
    \caption{\textbf{Pairing states in the orbital basis.} Nonzero pairing amplitudes of the superconducting order parameter in the orbital basis for the $s_\pm$ and $s_{++}$ (\textbf{a}), $s$ (\textbf{b}), interorbital $d_{xz}$ (\textbf{c}) and cuprate-like $d$ (\textbf{d}) states. Arrows indicate on-site pairing within a layer ($\Delta_{x}$ and $\Delta_{z}$ in \textbf{a} and \textbf{b}, $\Delta_{xz}$ in \textbf{c}), pairing between the two vertically stacked Ni sites of the bilayer ($\Delta_{x}^{\perp}$ and $\Delta_{z}^{\perp}$ in \textbf{a}), and pairing between nearest-neighbour sites within a layer ($\Delta_{x}$ in \textbf{d}). The $s_\pm$ and $s_{++}$ states share the same nonzero amplitudes and differ only in their values (Extended Data Table~\ref{tab:gaps}).}
    \label{fig:gapsorb}
\end{figure}

\begin{figure}[h!]
    \centering
    \includegraphics[width=0.51\linewidth]{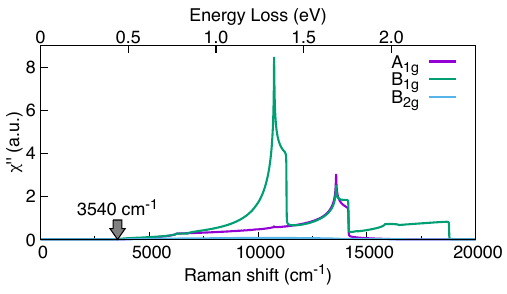}
    \caption{\textbf{Raman response in the normal state.} Raman response obtained from Eq.~(\ref{eq:fullRaman}) with $\Delta=0$ in the $A_{1g}$, $B_{1g}$, and $B_{2g}$ channels. Only interband transitions contribute, setting in above about $3500\,\mathrm{cm}^{-1}$.}
    \label{fig:Ramannormal}
\end{figure}

\begin{table}[h]
  \centering
  \caption{\textbf{Pairing amplitudes of the five considered pairing states.} Amplitudes of the superconducting order parameter in the orbital basis, in meV. For each state, the amplitudes are chosen such that the main pair-breaking peak lies near the measured peak energy. The $s_\pm$ state is given for the four parameter sets $\Delta'(1)$ to $\Delta'(4)$ of Fig.~\ref{fig:2}, with $\Delta'(1)$ the main scenario. The $s$ state is the special case of vanishing interlayer amplitudes, and the interorbital $d_{xz}$ and cuprate-like $d$ states involve amplitudes not contained in $\Delta'$.}
  \label{tab:gaps}
  \begin{tabular}{l|cccc}
    \hline
    State & $\Delta_{x}$ & $\Delta_{z}$ & $\Delta_{x}^{\perp}$ & $\Delta_{z}^{\perp}$ \\
    \hline
    $s_\pm$, $\Delta'(1)$ & $-1.8$ & $-6.5$ & $4.4$ & $11.8$ \\
    $s_\pm$, $\Delta'(2)$ & $-4.3$ & $-2.3$ & $6.9$ & $7.7$ \\
    $s_\pm$, $\Delta'(3)$ & $-2.6$ & $-5.3$ & $5.3$ & $10.5$ \\
    $s_\pm$, $\Delta'(4)$ & $1.4$ & $-11.3$ & $1.4$ & $16.6$ \\
    $s_{++}$ & $8.7$ & $4.3$ & $-4.3$ & $-2.2$ \\
    $s$ & $11.3$ & $9.9$ & $0$ & $0$ \\
    \hline
    $d_{xz}$ & \multicolumn{4}{l}{$\Delta_{xz} = 11.3$} \\
    $d$ & \multicolumn{4}{l}{$\Delta_{x} = 21.1\,(\cos k_x - \cos k_y)/2$} \\
    \hline
  \end{tabular}
\end{table}

\begin{figure}[h!]
    \centering
    \includegraphics[width=0.99\linewidth]{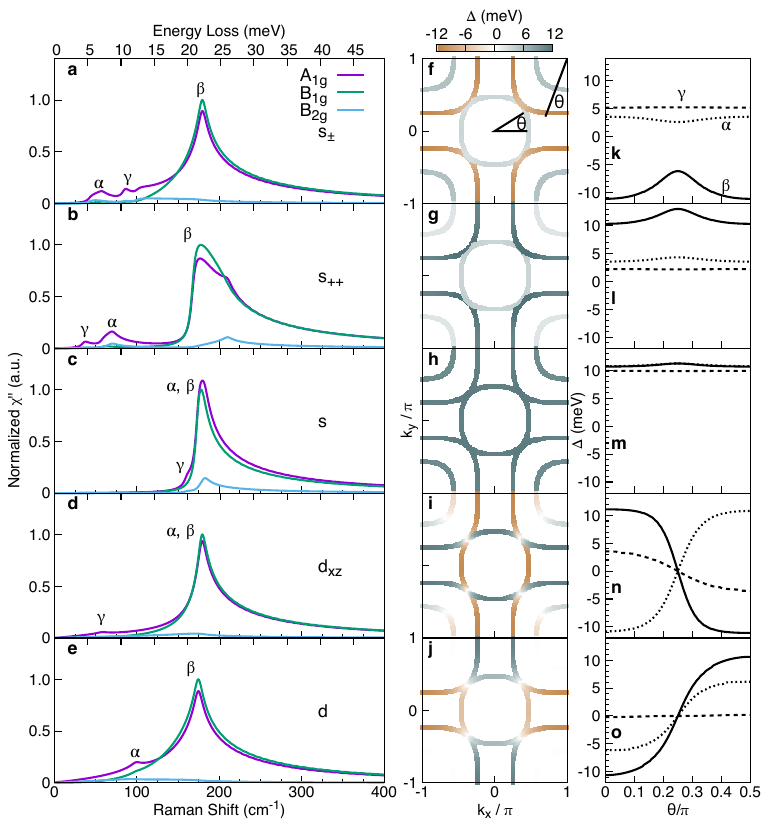}
    \caption{\textbf{Raman response and gap structure of the five pairing states.} The rows show $s_\pm$ (\textbf{a}, \textbf{f}, \textbf{k}), $s_{++}$ (\textbf{b}, \textbf{g}, \textbf{l}), $s$ (\textbf{c}, \textbf{h}, \textbf{m}), interorbital $d_{xz}$ (\textbf{d}, \textbf{i}, \textbf{n}) and cuprate-like $d$ (\textbf{e}, \textbf{j}, \textbf{o}). \textbf{a}-\textbf{e}, Raman response in the $A_{1g}$ (purple), $B_{1g}$ (green) and $B_{2g}$ (light blue) channels with broadening $\Gamma = 4\,\mathrm{cm}^{-1}$. The labels $\alpha$, $\beta$ and $\gamma$ mark the sheets from which the peaks arise. \textbf{f}-\textbf{j}, Gap on the Fermi-surface sheets, with the colour scale in meV. \textbf{k}-\textbf{o}, Gap versus angle $\theta$ on the $\beta$ (solid line), $\gamma$ (dashed line) and $\alpha$ (dotted line) sheets. For the $\alpha$ sheet, $\theta$ is measured from the centre of the Brillouin zone, and for the $\beta$ and $\gamma$ sheets from ${\bf k} = (\pi, \pi)$, as indicated in \textbf{f}.}
    \label{fig:Ramansymm}
\end{figure}

\end{document}